\documentclass{SciPost}

\hypersetup{
    colorlinks,
    linkcolor={red!50!black},
    citecolor={blue!50!black},
    urlcolor={blue!80!black}
}

\usepackage[bitstream-charter]{mathdesign}
\usepackage{orcidlink}
\usepackage{xspace}
\usepackage{booktabs}
\usepackage{enumitem}
\usepackage{siunitx}
\usepackage{tabularx}
\usepackage{cleveref}

\DeclareSymbolFont{usualmathcal}{OMS}{cmsy}{m}{n}
\DeclareSymbolFontAlphabet{\mathcal}{usualmathcal}

\fancypagestyle{SPstyle}{
\fancyhf{}
\lhead{\colorbox{scipostblue}{\bf \color{white} ~SciPost Physics Community Reports }}
\rhead{{\bf \color{scipostdeepblue} ~Submission }}

\fancyfoot[C]{\textbf{\thepage}}
}

\newcommand{\dd}{\mathrm{d}}

\newcommand{\pythia}{\textsc{Pythia}\xspace}

\providecommand{\mgseven}{\textsc{MadGraph7}\xspace}
\providecommand{\mgfive}{\textsc{MadGraph5\_\allowbreak aMC@NLO}\xspace}
\providecommand{\madgraph}{\mgfive}
\providecommand{\madmatrix}{\textsc{MadMatrix}\xspace}
\providecommand{\madspace}{\textsc{MadSpace}\xspace}
\providecommand{\madnis}{\textsc{MadNIS}\xspace}
\providecommand{\amplicol}{\textsc{AmpliCol}\xspace}
\providecommand{\pyamplicol}{\textsc{pyAmpliCol}\xspace}
\providecommand{\madspintwo}{\textsc{MadSpin2}\xspace}
\providecommand{\cudacpp}{\textsc{CUDACPP}\xspace}

\providecommand{\herwig}{\textsc{Herwig}\xspace}
\providecommand{\matchbox}{\textsc{Matchbox}\xspace}
\providecommand{\powheg}{\textsc{Powheg}\xspace}
\providecommand{\powhegbox}{\textsc{PowhegBox}\xspace}

\providecommand{\sherpa}{\textsc{Sherpa}\xspace}
\providecommand{\alaric}{\textsc{Alaric}\xspace}
\providecommand{\comix}{\textsc{Comix}\xspace}
\providecommand{\acraic}{\textsc{Acraic}\xspace}
\providecommand{\amegic}{\textsc{Amegic}\xspace}
\providecommand{\ahadic}{\textsc{Ahadic}\xspace}
\providecommand{\pepper}{\textsc{Pepper}\xspace}
\providecommand{\recola}{\textsc{Recola}\xspace}
\providecommand{\VALO}{\texttt{VALO1.0}\xspace}
\providecommand{\PLgamma}{\texttt{PL}\ensuremath{\gamma}\texttt{26}\xspace}

\providecommand{\rivet}{\textsc{Rivet}\xspace}
\providecommand{\yoda}{\textsc{Yoda}\xspace}
\providecommand{\contur}{\textsc{Contur}\xspace}
\providecommand{\professor}{\textsc{Professor}\xspace}
\providecommand{\lhapdf}{\textsc{LHAPDF}\xspace}
\providecommand{\agentrivet}{\textsc{AgentRivet}\xspace}
\providecommand{\petrifyml}{\textsc{petrifyML}\xspace}
\providecommand{\hztool}{\textsc{HZTool}\xspace}

\begin{document}

\pagestyle{SPstyle}

\begin{center}{\Large \textbf{\color{scipostdeepblue}{
Monte Carlo Event Generators for Particle Physics:\\
MCnet Status Report for 2026\\
}}}\end{center}

\begin{center}\textbf{
Christian Bierlich\,\orcidlink{0000-0002-3978-6085}\textsuperscript{1},
Enrico Bothmann\,\orcidlink{0000-0001-6786-6843}\textsuperscript{2},
Christian G\"utschow\,\orcidlink{0000-0003-0857-794X}\textsuperscript{3},\\
Daniele Massaro\,\orcidlink{0000-0002-1013-3953}\textsuperscript{2},
Tomasz Procter \orcidlink{0000-0002-6534-9153}\textsuperscript{4} and
James Whitehead\,\orcidlink{0000-0001-7207-738X}\textsuperscript{4}
}\end{center}

\begin{center}\emph{on behalf of the MCnet collaboration}\end{center}

\begin{center}
{\bf 1} Department of Physics, Lund University, Sölvegatan 14A, Lund, Sweden
\\
{\bf 2} IT Department, CERN, 1211 Geneva 23, Switzerland
\\
{\bf 3} Centre for Advanced Research Computing, University College London, Gower Street, London, WC1E 6BT, United Kingdom
\\
{\bf 4} Jagiellonian University,
ul.\ prof.\ Stanis\l{}awa \L{}ojasiewicza 11, 30-348
Krak\'{o}w, Poland
\\[\baselineskip]
\href{mailto:MCnet-contact@cern.ch}{\small MCnet-contact@cern.ch}
\end{center}

\section*{\color{scipostdeepblue}{Abstract}}
\textbf{\boldmath{%
This report inaugurates a proposed series of annual MCnet status reports, based on presentations and discussions at the LPCC Monte Carlo Working Group plenary. It provides a concise overview of recent developments, ongoing activities, outstanding challenges and near-term priorities for the MCnet event generators and related tools. The aim is to establish a citable record of the community's ongoing work, complementing the dedicated publications and documentation of the individual projects.
}}

\vspace{\baselineskip}

\noindent\textcolor{white!90!black}{%
\fbox{\parbox{0.975\linewidth}{%
\textcolor{white!40!black}{\begin{tabular}{lr}%
  \begin{minipage}{0.6\textwidth}%
    {\small Copyright attribution to authors. \newline
    This work is a submission to SciPost Phys. Comm. Rep. \newline
    License information to appear upon publication. \newline
    Publication information to appear upon publication.}
  \end{minipage} & \begin{minipage}{0.4\textwidth}
    {\small Received Date \newline Accepted Date \newline Published Date}%
  \end{minipage}
\end{tabular}}
}}
}


\vspace{10pt}
\noindent\rule{\textwidth}{1pt}
\setcounter{tocdepth}{1}
\tableofcontents
\noindent\rule{\textwidth}{1pt}
\vspace{10pt}


\section{Introduction}
\label{sec:intro}

The MCnet collaboration has supported the development, maintenance and dissemination of Monte Carlo event generators and associated tools for particle physics for more than two decades. These tools form an essential part of the simulation infrastructure used by experiments at the LHC and beyond, and their continued development relies on close interactions between the generator authors, experimental users and the wider phenomenology community.

The LPCC Monte Carlo Working Group provides an important forum for these interactions. Its annual plenary meeting brings together representatives of the major event generators and associated tools to review recent developments, discuss ongoing challenges and priorities, and exchange feedback with the experimental community.

This document is the first in a proposed series of annual MCnet status reports, building on the presentations and discussions at the LPCC Monte Carlo Working Group plenary. The intention is to establish a lightweight, publicly accessible and citable record of the ongoing development of Monte Carlo event generators and related tools. By capturing these updates in a consistent format each year, we hope to provide a useful reference for experimental users, document shared challenges and priorities, and establish a historical record of progress across the generator community.

The report covers developments in \textsc{MadGraph7}, \textsc{Herwig}, \textsc{Pythia}, \textsc{Sherpa} and the CEDAR tools, with contributions prepared by representatives of the respective development teams. Each contribution summarises significant developments over approximately the preceding twelve months, highlights ongoing work and outstanding challenges, and outlines near-term priorities, including relevant feedback and requests from experimental users.


The scope is deliberately limited. This report is neither intended as a comprehensive review of the generators and tools, nor as a substitute for their dedicated publications, documentation or release notes. Instead, it provides a concise snapshot of the state of development and the priorities of the community at a particular point in time. Readers interested in specific technical developments should consult and cite the corresponding primary literature referenced in the individual contributions.

Several common themes emerge from the developments reported in this inaugural edition. These include improving the computational efficiency of event generation in preparation for the HL-LHC, extending the precision and scope of perturbative calculations, developing more systematic approaches to non-perturbative modelling and its uncertainties, and exploiting machine-learning techniques across the simulation and analysis chain. Alongside these physics developments, considerable effort is devoted to software infrastructure, reproducibility, analysis preservation and the long-term sustainability of the tools. Together, these activities reflect the evolving requirements of current and future particle physics experiments.

We envisage this report becoming an annual publication, providing a convenient entry point to the year’s developments while, over time, building a record of evolving capabilities, challenges and priorities within the Monte Carlo generator community.

\section{MCnet short-term studentships}
\label{sec:shorties}

Through its short-term studentship programme, MCnet supports early-career researchers in contributing to the development of Monte Carlo event generators and related tools, fostering knowledge exchange and collaboration across the network. We gratefully acknowledge the financial support of the LHC Physics Centre at CERN (LPCC), which makes this programme possible. The students and projects are listed in Table~\ref{tab:shorties}, in recognition of their contributions to the development activities of the collaboration.

\begin{table}[htbp]
  \centering
  \small
  \caption{MCnet short-term studentships undertaken during the
    reporting period (October 2025--October 2026), highlighting
    student contributions to the development of Monte Carlo
    event generators and related tools.}
  \begin{tabularx}{\textwidth}{@{}llX@{}}
    \toprule
    Student & Host institution(s) & Project \\
    \midrule
    Beltran Fernandez Barbadillo & CERN & Leading-colour surrogates for hardware-accelerated multi-parton event generation in Pepper \\
    Cedric Verstege & CERN & SIMD acceleration for matrix-element calculations in Pepper \\
    Eda Erdogan & CERN & Accessible SM calculations for the LHC \\
    Karim Kandeel & Durham & Extending Matchbox for Automated BSM UFO Matrix Element Integration in Herwig 7 \\
    Luke Grazette & Sheffield & Photon-induced processes at the LHC \\
    Van Dung Le & CERN & Novel measurement of quark/gluon jets at the LHC using OpenData \\
    Vithyaban Narendran & UCL & Leveraging HERA data for LHC tuning \\
    Siddharth Sule & Krak\'ow/CERN & GPU-accelerated KrkNLO matching with GAPS \\
    \bottomrule
  \end{tabularx}
  \label{tab:shorties}
\end{table}

\section{\mgseven}
\vspace{-1em}
\noindent\textit{Contributor:} D.\ Massaro, CERN. For the \textsc{MadGraph} team.\\

\mgseven~\cite{Argyropoulos:2026dte} is a framework for the automated computation of tree-level and next-to-leading-order (NLO) cross sections, and for the generation of the corresponding events, including matching to parton showers, for arbitrary processes within and beyond the Standard Model.
Starting from a physics model and a user-defined process, it writes ready-to-run code for the corresponding matrix elements, and generates events in the Les Houches Event format.
\mgseven builds on and incorporates the capabilities of \mgfive~\cite{Alwall:2011uj,Alwall:2014hca}, introducing hardware acceleration by design for leading-order (LO) processes through a complete redesign of the matrix-element calculation and of the phase-space sampling.
\mgseven was publicly released in December 2026, together with a detailed description of its components and performance~\cite{Argyropoulos:2026dte}.
This contribution summarises its main features and its LO performance.

The main motivation behind \mgseven comes from the computing needs of the HL-LHC era.
In the HL-LHC projections of the experiments, event generation accounts for a sizeable fraction of the CPU budget, around 10--20\% for CMS and ATLAS, and the CPU resources expected to be available are not sufficient to cover the experiments' needs~\cite{CMS-DP-2026-004,CERN-LHCC-2022-005,ATLAS:2020pnm}.
At the same time, GPUs have become fundamental components of HPC clusters, and vector instructions are available on practically any modern CPU.
The simulation of the hard scattering is particularly well suited to exploiting these resources, since the same sequence of operations is repeated independently for every phase-space point.
This makes it possible to adopt \emph{data-parallel} execution, either through Single Instruction, Multiple Data (SIMD) vector instructions on CPUs, or through Single Instruction, Multiple Threads (SIMT) execution on GPUs.

\subsection{Hardware-accelerated leading-order event generation}
Here, we introduce the main new components of \mgseven, which are at the core of its LO event generation.

\subsubsection{\madmatrix}
\madmatrix is the component of \mgseven dedicated to the hardware-accelerated computation of LO matrix elements.
It originates from the \cudacpp plugin of \mgfive~\cite{Hagebock:2025jyk,Valassi:2025gmq}, whose capabilities are now fully integrated into \mgseven as its default output mode.
\madmatrix generates the helicity amplitudes in C++, with support for SIMD instruction sets (SSE4.2, AVX2 and AVX-512) on CPUs, and for CUDA and HIP on GPUs.
This is crucial for complex processes, where profiling of typical event-generation runs shows that the evaluation of the matrix element is the main bottleneck, since the cost of conventional diagram-based matrix-element evaluation grows factorially with the number of final-state particles.

The numerical precision of \madmatrix has been studied in detail.
Single-precision (FP32) arithmetic can be up to twice as fast as double precision (FP64), and faster still on GPUs with limited FP64 support, but a pure FP32 evaluation does not always keep the relative deviation from the FP64 result below $1\%$.
A mixed-precision mode therefore uses FP64 only where numerical cancellations can occur, namely for the momenta and the propagator denominators, and FP32 everywhere else.
It is more accurate than FP32 and gives a higher matrix-element throughput than FP64, on both CPUs and GPUs, and is therefore the default of \madmatrix.
For electroweak vector-boson fusion and scattering, its accuracy relies on the Feynman-diagram gauge~\cite{Chen:2022gxv,Chen:2022xlg,Hagiwara:2024xdh}, to which \mgseven switches automatically whenever a massive vector propagator is attached to anything other than a conserved current.

\subsubsection{\madspace and \madnis}
\madspace~\cite{Heimel:2026hgp} is a new modular library for phase-space sampling and event generation, written in C++ with native GPU support, and the default LO integrator of \mgseven, in place of the Fortran \textsc{MadEvent}~\cite{Maltoni:2002qb}.
It implements several phase-space mappings in a flexible way, including the multi-channel mappings of \mgfive, and performs all computations on batches of events, allowing an end-to-end workflow on the device.
Matrix elements are called through a common interface, \textsc{UMAMI}, which is also used for user-defined cuts, scales and parton densities.
\madspace can also be used as a standalone tool through its Python interface, and, thanks to a built-in PDF interpolator compatible with the \textsc{LHAPDF} grid format, it has no external dependencies.

The sampling is further improved by \madnis~\cite{Heimel:2022wyj,Heimel:2023ngj,Heimel:2024wph,Heimel:2026uiv}, which uses neural networks to learn both the channel weights of the multi-channel decomposition and the mapping of each channel, through normalising flows.
It also samples discrete degrees of freedom, such as the flavour configurations, allowing several subprocesses to be included in a single training run.
\madnis is fully integrated with \madspace, which provides a native C++, CUDA and HIP implementation of the normalising flows, and its training and event generation can run concurrently~\cite{Heimel:2026uiv}.
In \mgseven, the neural importance sampling hyperparameters are determined from a short \textsc{VEGAS} survey, and the choice between \madnis and \textsc{VEGAS} is made automatically, based on the final-state multiplicity and the requested number of events.
\madnis is used by default where its training is expected to pay off.
The generated distributions agree with an independent high-statistics \mgfive baseline for top-pair and Drell--Yan production with jets, in the bulk as well as in the tails, and for $pp\to t\bar t+3j$ the training cost is already amortised after a few thousand unweighted events~\cite{Heimel:2026uiv}.
For $pp\to t\bar t+nj$, the gain in unweighting efficiency with respect to \textsc{VEGAS} grows with the multiplicity, from about 2 for $n=0$ to about 100 for $n=3$.
Across a broad set of LHC processes and without any process-specific tuning, \madnis generates unweighted events up to about 250 times faster than \textsc{VEGAS} on the same GPU, excluding the one-off training, with the largest gains at high multiplicity~\cite{Heimel:2026uiv}.

\subsubsection{\amplicol}
Multi-jet signatures with five or more jets, typical of hadronic decays and of many searches for new physics, are particularly demanding.
Well-known recursive techniques~\cite{Berends:1987me} reduce the cost of evaluating the matrix element, but the generation of \emph{unweighted} events remains challenging: the full-colour integrand is not only expensive but also sharply structured, which makes its integration inefficient, so that the full-colour matrix element has to be evaluated for many phase-space points per unweighted event.
\amplicol~\cite{Frederix:2024uvy,Frederix:2026ejl} decouples the integration efficiency from the colour accuracy: unweighted events are first generated with the leading-colour approximation of the matrix element, which is fast to evaluate and, thanks to its simpler phase-space structure, can be integrated and unweighted efficiently, and are then reweighted to full colour, with a secondary unweighting.
Since the leading-colour approximation follows the full-colour matrix element closely over the whole phase space, fewer than two full-colour matrix-element evaluations are required per unweighted phase-space point, on average.
As a result, the time needed to generate unweighted full-colour events exhibits only exponential rather than factorial growth with multiplicity for multi-jet, $t\bar t$+jets, $ZZ$+jets and Drell--Yan+jets production with up to seven or eight final-state particles~\cite{Frederix:2026ejl}.
In \mgseven, the \amplicol method takes its leading-colour and full-colour matrix elements from \pyamplicol~\cite{Frederix:2026lml}, a recursive generator of tree-level matrix elements for UFO models, and uses \madspace and \madnis for the phase-space sampling.

\subsection{Performance}
\begin{figure}[t]
  \centering
  \includegraphics[width=0.8\textwidth]{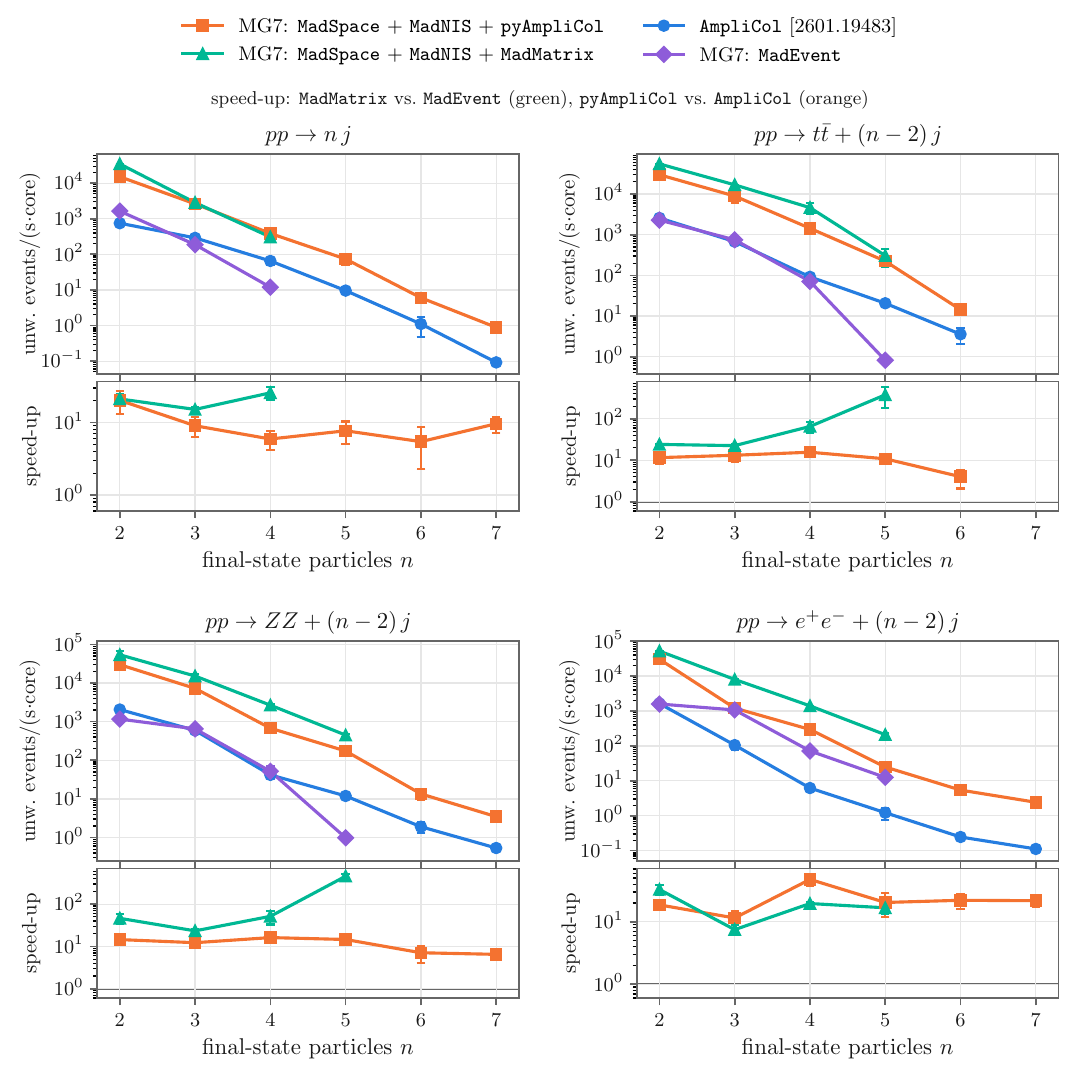}
  \caption{Unweighted full-colour events per second on a single core of an AMD EPYC 7452 CPU as a function of the number of final-state particles $n$ for $pp\to nj$, $pp\to t\bar t+(n-2)j$, $pp\to ZZ+(n-2)j$ and $pp\to e^+e^-+(n-2)j$.
  \mgseven with \madspace and \madnis, combined with either \madmatrix (green) or \pyamplicol (orange), is compared with \mgseven using \textsc{MadEvent} (purple) and with the standalone Fortran implementation of \amplicol~\cite{Frederix:2026ejl} (blue).
  The lower panels show the speed-up of the \madmatrix setup with respect to \textsc{MadEvent} and of \pyamplicol with respect to \amplicol.
  Figure adapted from Ref.~\cite{Argyropoulos:2026dte}.}
  \label{fig:mg7-throughput}
\end{figure}

\Cref{fig:mg7-throughput}, adapted from Ref.~\cite{Argyropoulos:2026dte}, summarises the LO performance of \mgseven for multi-jet, $t\bar t$+jets, $ZZ$+jets and Drell--Yan+jets production with up to seven final-state particles.
It shows the number of unweighted full-colour events generated per second on a single core of an AMD EPYC 7452 CPU for two \mgseven setups, which both sample the phase space with \madspace and \madnis.
The first evaluates the full-colour matrix element with \madmatrix, while the second uses the \amplicol method with \pyamplicol.
Both are compared with \mgseven using \textsc{MadEvent} with full-colour Fortran matrix elements, and with the standalone Fortran implementation of \amplicol~\cite{Frederix:2026ejl}.
All \mgseven results are obtained from gridpack runs, so that the one-off costs of compiling the code and, where applicable, training the \madnis networks are not included.
Wherever it can be used, the \madmatrix setup is 1.4 to 8 times faster than \pyamplicol, except for $pp\to 3j$ and $pp\to 4j$, where the two are comparable.
Its speed-up with respect to \textsc{MadEvent} is mostly between 10 and 50, and grows to several hundred for $pp\to t\bar t+3j$ and $pp\to ZZ+3j$.
At $pp\to 4j$ and $pp\to t\bar t+3j$, however, the full-colour matrix element starts to dominate the cost, and beyond them both the event generation and the \madnis training with \madmatrix quickly become prohibitive.
With \pyamplicol, the reach extends to seven final-state particles, with 0.89 unweighted full-colour events per second on a single core for $pp\to 7j$.
This is about ten times more than with the standalone \amplicol implementation, mainly owing to the higher unweighting efficiency reached with \madnis.
For both implementations, the throughput drops roughly exponentially, by a factor of about 5 to 7 per additional final-state particle on average.
A comparison of the vectorised CPU and GPU backends of \mgseven is given in Ref.~\cite{Argyropoulos:2026dte}.

\subsection{\madspintwo}
\textsc{MadSpin}~\cite{Artoisenet:2012st} decays heavy resonances in LO and NLO samples, retaining spin correlations and finite-width effects, based on Ref.~\cite{Frixione:2007zp}.
Its rewritten version, \madspintwo~\cite{Argyropoulos:2026qnd}, keeps the same physics framework, but, instead of evaluating the full production-and-decay matrix element, it computes the spin-density matrices of production and decay separately, and contracts them.
This lifts most of the historical limitations of the original implementation: decays are no longer restricted to two-body final states, loop-induced processes are supported, and samples with interference contributions, such as SMEFT interference terms, can be decayed.
\madspintwo also offers a treatment of off-shell effects based on the pole approximation, and an on-the-fly helicity decomposition of unpolarised samples, stored as additional event weights.
The density-matrix approach pays off for processes with expensive full matrix elements: for $t\bar t t\bar t$ production, it is about 25 times faster than the original implementation.
In \mgseven, \madspintwo generates the decay events with \madspace and evaluates the density matrices with \madmatrix, providing an additional speed-up of a factor of 2.1 to 3.2, and an overall speed-up of up to a factor of about 60 with respect to \mgfive for the most complex processes.

\subsection{Outlook}
\mgseven brings hardware acceleration and machine learning to the core of event generation: \madmatrix speeds up matrix-element-dominated processes, \madspace and \madnis speed up phase-space-dominated ones, and \amplicol extends the reach to very high multiplicities.
\mgseven is now publicly available, and a detailed description of its LO components and their performance is given in Ref.~\cite{Argyropoulos:2026dte}.
At NLO, the first release already evaluates the real-emission matrix elements with \madmatrix on vectorised CPUs, building on the multi-event interface of Ref.~\cite{Frederix:2026dyl}.
Further gains require a rewrite of the NLO framework around \madspace and \madnis, which will also open the way to GPU execution, as explored in Ref.~\cite{Valassi:2026pgd}, and to neural importance sampling at NLO~\cite{DeCrescenzo:2026tsp}.

\section{\textsc{Herwig} 7}
\label{sec:herwig}
\vspace{-1em}
\noindent\textit{Contributor:} J.\ Whitehead, Jagiellonian University, Krak\'ow. For the \herwig collaboration.\\

The \herwig collaboration is working towards the next major release of \herwig~7~\cite{Bellm:2015jjp,Bellm:2017bvx,Bellm:2019zci,Bewick:2023tfi},
\herwig~7.4, anticipated in 2027.
It recently completed
a comprehensive guide to the physics modelling within \herwig~7.3
\cite{Bellm:2025pcw}, a reference for the wider Monte Carlo community.

\subsection{Status and overview}
\label{sec:herwig:status}

Herwig 7 provides automated fixed-order calculations, NLO matching and multi-jet merging through the Matchbox module
\cite{Platzer:2011bc}, angular-ordered and dipole parton showers, spin-correlated decays, multiple-parton interactions, and cluster
hadronisation or string hadronisation via Pythia.
We refer 
to \cite{Bellm:2025pcw}, and the references therein,
for a detailed description of the modelling of \herwig~7.3,
and to the papers cited below for recent and upcoming work.

Recent research likely to influence future \herwig developments
includes
amplitude-level soft-gluon evolution with \textsc{CVolver}~\cite{Forshaw:2025bmo,Forshaw:2025fif},
GPU-accelerated NLO matching, showers and hadronisation~\cite{Seymour:2024fmq,Seymour:2025fpu,Sule:2026xda},
ML hadronisation~\cite{Chan:2023icm},
formal properties of dipole subtraction~\cite{Seymour:2026plx},
PDF factorisation schemes~\cite{Delorme:2025teo,Delorme:2026vln},
and autodifferentiable rejection sampling~\cite{Heller:2024onk}.
\herwig has also been used by its authors
to study
NLO-matched multi-boson production~\cite{Baglio:2024gyp,Rosario:2024aht},
non-perturbative corrections to dijet and $Z$+jet production~\cite{Gieseke:2024pqf},
photoproduction~\cite{Helenius:2024rth},
coherent and dissociative photon-induced production~\cite{Grazette:2026lem},
flavoured jet algorithms~\cite{Behring:2025ilo},
hadronic decays of GeV-scale scalars~\cite{Gieseke:2025gfq},
and multi-Higgs production~\cite{Papaefstathiou:2025meh,Fuks:2025gjv,Papaefstathiou:2026sfv}.

\subsection{Hard process and matching}
\label{sec:herwig:matching}

\matchbox \cite{Platzer:2011bc} uses an automated implementation of the Catani--Seymour dipole subtraction
formalism \cite{Catani:1996jh,Catani:2002hc}
to compute NLO corrections for arbitrary fixed-order QCD processes,
and to provide the perturbative input to
both subtractive (MC@NLO \cite{Frixione:2002ik})
and multiplicative (\powheg-style \cite{Nason:2004rx,Frixione:2007vw})
matching to both
parton showers,
as well as to the unitarised NLO multijet-merging
algorithm for the dipole shower \cite{Bellm:2017ktr}.
The internal structure of \matchbox
is in the process of being modified to reduce the fraction of negative event weights,
which dilute the statistical power of an event sample
(currently undergoing validation) \cite{Whitehead:2025ffi,matchboxmatchingtoappear}.

\subsubsection{KrkNLO matching for colour-singlet processes}

\begin{figure}[t]
	\centering
	\includegraphics[width=0.40\textwidth]{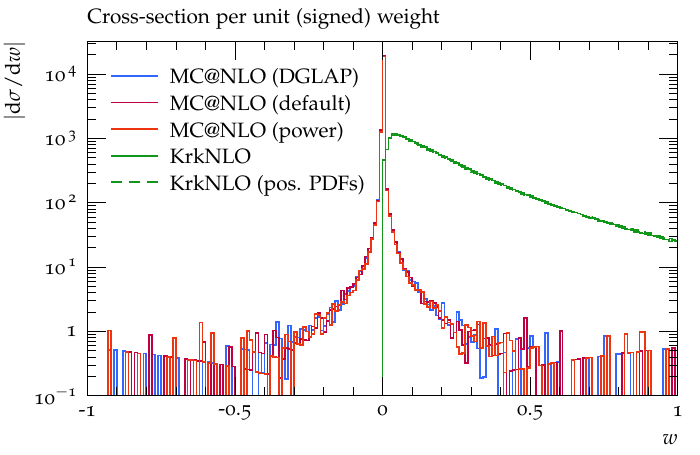}\hfill
	\caption{
    Event-weight distribution $|\dd \sigma/\dd w|$ for
		$Z\gamma$ production, KrkNLO vs MC@NLO starting-scale variants.
		Reproduced from~\cite{Sarmah:2025vnb}.}
	\label{fig:hw-krk}
\end{figure}

The KrkNLO method for parton-shower matching \cite{Jadach:2015mza,Jadach:2016qti}
has recently been extended
from Drell--Yan and Higgs production
\cite{Jadach:2015mza,Jadach:2016qti}
to arbitrary colour-singlet production
\cite{Sarmah:2024hdk}, and applied to the phenomenology of
a number of boson-production processes \cite{Sarmah:2025vnb}.

The KrkNLO method exploits the freedom to choose the factorisation scheme beyond leading order to simplify NLO matching for a
class of processes.
The `Krk' factorisation scheme \cite{Jadach:2016acv,Delorme:2025teo}
is defined to absorb the collinear convolution terms arising within the dipole
shower into the PDFs.
This allows NLO accuracy to be achieved by local multiplicative reweights.

Unlike MC@NLO, KrkNLO does not introduce a starting-scale ambiguity, and unlike \powheg, it does not require a suppression factor to control unwanted exponentiation of the
real matrix element away from the singular region.
Because the KrkNLO method avoids explicit subtraction,
for the processes considered to date, the
use of positive-definite PDF sets has been found to give positive event weights
(see \cref{fig:hw-krk}).

\subsubsection{Polarised DIS at NLO+PS with spin correlations}

Polarised deep-inelastic scattering provides a direct probe of
the spin structure of the proton.
The EIC will extend measurements of polarised DIS to a much broader range in $x$ and $Q^2$,
with differential final-state information.
Exploiting this requires fully-exclusive simulations in which the spin information
of the polarised beams is propagated consistently through both the hard process and the parton shower.
Ref.~\cite{Masouminia:2026bhk} details the implementation in \herwig of polarised DIS
at NLO using the \powheg method, extending the existing unpolarised implementation~\cite{DErrico:2011wfa}.%
\footnote{See also~\cite{Borsa:2024rmh} for polarised DIS at NLO+PS in the \powhegbox framework.}
The helicity PDFs $\Delta f_i$ enter through a spin-density matrix for each incoming parton,
which is passed to the shower's spin-correlation algorithm~\cite{Richardson:2018pvo}.

The spin information can be passed to the shower either
from the spin-density matrix of the polarised Born process,
or, alternatively, from the spin-density matrix of an accepted \powheg real emission.
Comparisons of simulations with full spin correlations, Born-level initialisation only, and no spin correlations reveal a visible effect on observables sensitive to a third jet.
In contrast, the additional real-emission spin information is not resolved as a robust separate effect
within the available Monte Carlo precision.

\begin{figure}[t]
  \centering
  \includegraphics[width=0.32\textwidth]{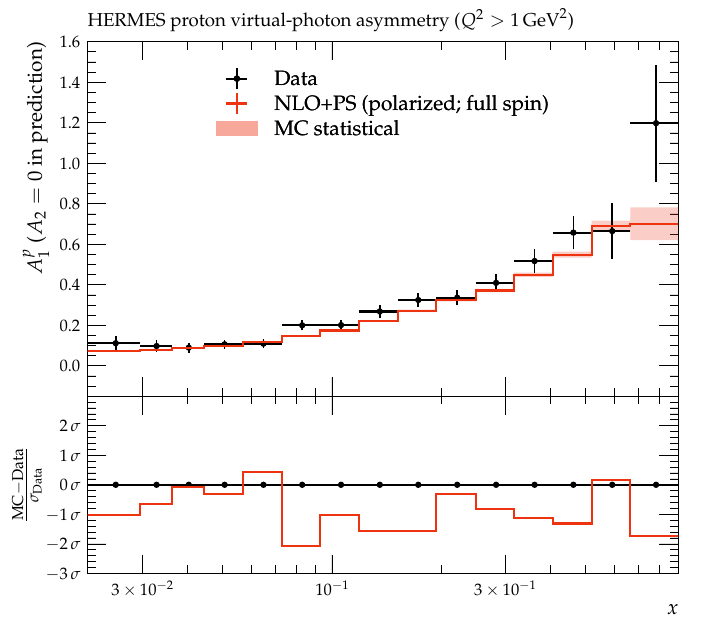}\hfill
  \includegraphics[width=0.32\textwidth]{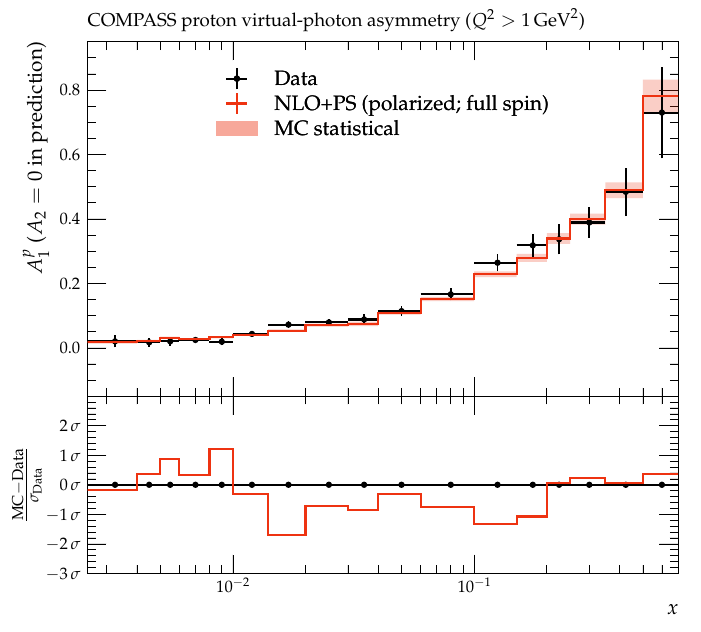}\hfill
  \includegraphics[width=0.32\textwidth]{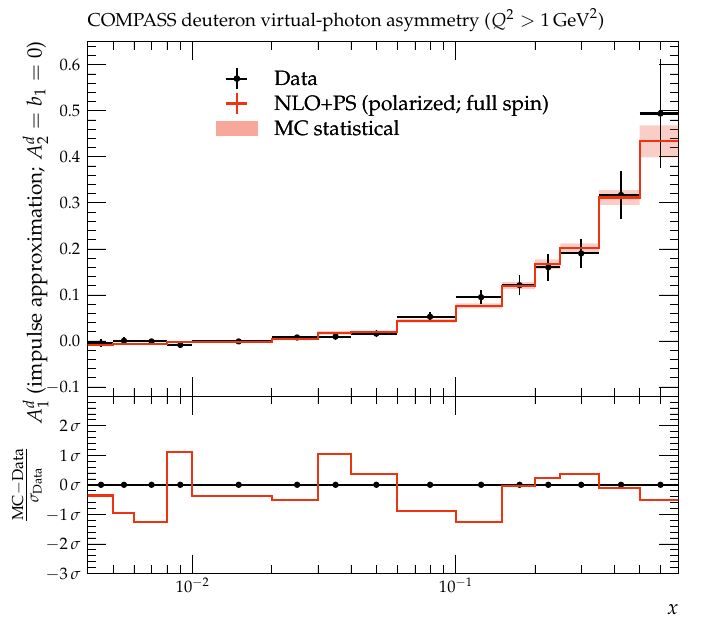}
  \caption{\textsc{Preliminary}.
    Virtual-photon asymmetry $A_1$ as a function of Bjorken $x$ for $Q^2>1$\,GeV$^2$,
    from \herwig~7 at NLO+PS with full spin correlations~\cite{Baldonado:2026PolarizedDISPheno},
    compared with HERMES proton data
    (left, 27.6\,GeV $e^+$)~\cite{HERMES:2006jyl},
    and COMPASS proton (centre, 200\,GeV $\mu^+$)~\cite{COMPASS:2015mhb}
    and deuteron (right, 160\,GeV $\mu^+$)~\cite{COMPASS:2016jwv} data.
    Bands show MC statistical uncertainty.
    Reproduced from~\cite{Baldonado:2026PolarizedDISPheno}.}
  \label{fig:hw-pdis-a1}
\end{figure}

First phenomenological studies are in progress~\cite{Baldonado:2026PolarizedDISPheno}.
With the experimental selections implemented in \rivet~\cite{Bierlich:2024vqo} and \texttt{NNPDFpol2.0}~\cite{Cruz-Martinez:2025ahf} helicity PDFs,
preliminary predictions for the virtual-photon asymmetry $A_1(x)$
show good overall agreement with
data (\cref{fig:hw-pdis-a1}).

\subsection{Parton showers}
\label{sec:herwig:showers}

The core QCD evolution algorithms of the angular-ordered and dipole showers
will remain unchanged in \herwig~7.4, while their physics capabilities continue to be extended.
Beyond QCD, the angular-ordered shower interleaves QED and EW radiation by default,
with further extensions to quarkonium and BSM
(the latter is discussed in \cref{sec:herwig:bsm}).
The \herwig dipole shower codebase has recently been used as a testbed for the study of
NLL shower algorithms
\cite{Forshaw:2020wrq,Dasgupta:2020fwr},
including their interaction
with the existing cluster hadronisation model~\cite{Holguin:2026trd}.

\subsubsection{Quarkonium parton shower}
\label{sec:herwig:quarkonium}

\herwig~7.4 will include a quarkonium parton shower
within the angular-ordered shower,
based on non-relativistic QCD (NRQCD) factorisation~\cite{Bodwin:1994jh},
as detailed in~\cite{Masouminia:2025kec}.
Embedding NRQCD within the shower enables quarkonium production through radiation from quarks and gluons in arbitrary hard processes, with fragmentation, feed-down from excited states, and the surrounding event treated consistently within the fully exclusive simulation.%
\footnote{A process-independent NRQCD shower with similar aims has also recently been implemented in \pythia~8~\cite{Cooke:2023ldt}.}

The implementation
uses the same quasi-collinear kinematics as for QCD,
and follows the approach previously used for the electroweak~\cite{Masouminia:2021kne},
BSM~\cite{Lee:2023hef} and dark-sector~\cite{Kulkarni:2024okx} showers.
Splitting functions are derived from the production amplitudes, with explicit spin and colour
projections of the $Q\overline{Q}$ pair onto the bound state.
The colour-octet transition is modelled as a fixed probability per unit evolution variable,
governed by an effective octet matrix element.
Spin correlations and polarisation are retained through the helicity amplitudes of the splittings.

\begin{figure}[t]
  \centering
  \includegraphics[width=0.38\textwidth]{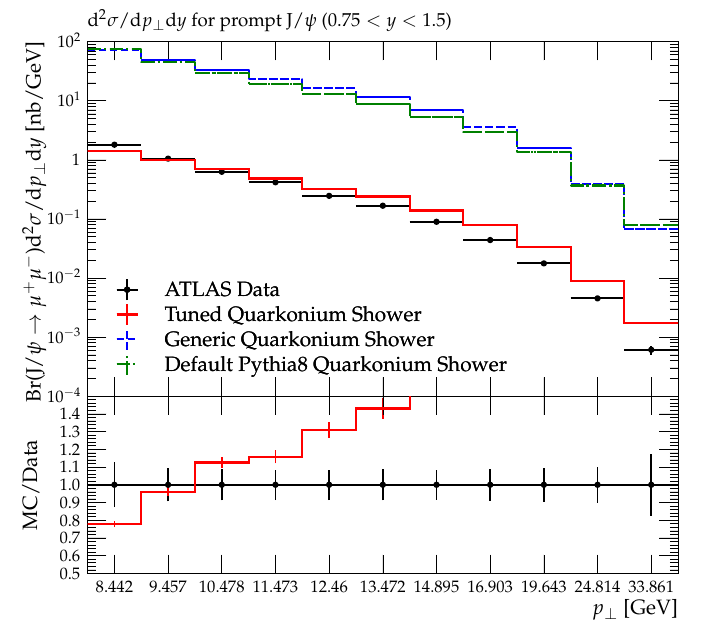}
  \includegraphics[width=0.38\textwidth]{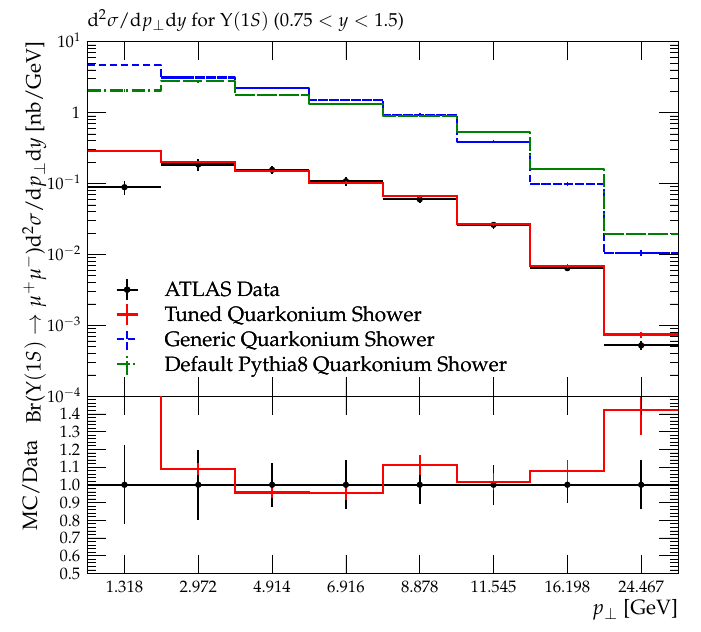}
  \caption{Differential cross-sections $\dd^2\sigma/\dd p_\perp \dd y$ for prompt $J/\psi$ (left) and $\Upsilon(1S)$ (right)
    production at $\sqrt{s}=5.02$\,TeV for $0.75<|y|<1.5$,
    compared with ATLAS data~\cite{ATLAS:2017prf}:
    the \herwig quarkonium shower with tuned (red) and generic (blue) parameters,
    and \pythia~8.313 quarkonium shower (green).
    Reproduced from~\cite{Masouminia:2025kec}.}
  \label{fig:hw-quarkonium}
\end{figure}

The non-perturbative colour-singlet parameters
are extracted from measured decay widths where these are available, and otherwise taken from potential-model calculations~\cite{Eichten:2019hbb};
the colour-octet parameters are then tuned to LHC measurements of prompt production of
$J/\psi$, $\psi(2S)$, $\chi_{cJ}$ and $\Upsilon(nS)$, using only data with $p_\perp > 10$\,GeV,
where the perturbative description is expected to be reliable.
Representative results are shown in \cref{fig:hw-quarkonium},
compared with ATLAS measurements of prompt $J/\psi$ and $\Upsilon(1S)$ production
at $\sqrt{s}=5.02$\,TeV~\cite{ATLAS:2017prf}.

\subsubsection{EW radiation and interleaving}

The angular-ordered QCD shower is NLL-accurate for global $e^+e^-$ event shapes~\cite{Bewick:2019rbu}, with a consistent treatment of initial-state radiation~\cite{Bewick:2021nhc}.
Within \herwig~7.3, the QCD$\oplus$QED$\oplus$EW shower
with
helicity-dependent EW splitting functions~\cite{Masouminia:2021kne,Bewick:2023tfi}
allows for the interleaving of emissions from other sectors on a
common angular-ordered evolution scale.
A switchable, gauge-invariant treatment of longitudinal $W/Z$ radiation has also been developed, combining a subtraction remainder with Goldstone-boson matching fixed by Ward identities, and leaving the transverse sector unchanged~\cite{Masouminia:2026udz}.
A tune of the interleaved shower and cluster model to observables sensitive to soft, wide-angle radiation
from LEP,
the Tevatron and the LHC has been performed to investigate the effect of interleaving,
and found that interleaving preserves the QCD
properties of the shower~\cite{Masouminia:2026nvg}.

\subsection{Hadronisation and tuning}
\label{sec:herwig:hadronisation}

Increasing precision requirements motivate a more rigorous treatment of non-perturbative modelling, both in terms of the formal properties of the models and the quantification of their uncertainties.
Towards the former, we outline studies of the model dependence on the shower cutoff scale;
towards the latter, 
efforts to
interface \herwig's perturbative modelling to the
\pythia
string hadronisation model, in addition to its own cluster model code.

\subsubsection{Dynamical cluster model}

The shower cutoff $Q_0$ has a formal role as an infrared factorisation scale separating the
perturbative evolution phase from the non-perturbative hadronisation~\cite{Platzer:2022jny}, beyond its status as one of many tunable parameters.
Hadron-level predictions should then be independent of $Q_0$ within the range in
which perturbation theory can be trusted, with the hadronisation-model parameters
compensating, at least approximately, for changes in $Q_0$.

Ref.~\cite{Hoang:2024nqi} tests this for the angular-ordered shower and cluster model
using the $e^+e^-$ 2-jettiness distribution, for which the shower is NLL-accurate and
the parton-level $Q_0$ dependence is known from QCD factorisation~\cite{Hoang:2018zrp}.
Tunes performed for a range of $Q_0$ values between 1 and 2\,GeV
show that the default cluster model does not satisfy these constraints to the required precision.
The new \emph{dynamical} cluster model uses
a dynamically generated gluon-mass distribution and shower-like kinematics for the
non-perturbative $g\to q\bar q$ splitting, and cluster fission modelled on the
$q \to qg \to q q'\bar q'$ branching sequence.
This separates the `hard' parameters expected to be correlated with $Q_0$ from the `soft' ones
that should be $Q_0$-independent.
The resulting hadron-level predictions are substantially less dependent on $Q_0$, with much better consistency with the factorisation
constraints, while describing LEP data as well as the default tune.
Complementary work proposes theoretically-motivated matrix elements for cluster fission
and cluster decay as building blocks of the cluster model,
together with observables designed to constrain each building block separately~\cite{Gieseke:2025mcy}.

\subsubsection{Lund string hadronisation with the AO shower: the LH tune}

Within \herwig, the default hadronisation model uses cluster hadronisation~\cite{Webber:1983if},
based on colour preconfinement~\cite{Amati:1979fg}.
A \texttt{C++} bridge code is available to interface between \herwig and the \pythia 8 hadronisation models~\cite{Bierlich:2022pfr},
\texttt{TheP8I}~\cite{Bellm:2019owc,Lonnblad:TheP8I},
and has recently been extended to include colour reconnection (using the \pythia `QCD-based' scheme~\cite{Christiansen:2015yqa,Bewick:2023tfi,Divisova:2025xqp}).

In Ref.~\cite{Divisova:2025xqp} the string hadronisation model, including the colour-reconnection model,
was tuned together with the \herwig angular-ordered shower and the \herwig underlying-event model,
resulting in the `Les Houches' (LH) tune, which will be included in \herwig~7.4.
The tune was performed in four stages, 
constraining fragmentation with LEP data, initial-state shower parameters with LHC $Z$-boson measurements, and MPI and colour-reconnection parameters with multi-energy LHC and Tevatron data.
As a result, it is possible to interchange
between the string and cluster hadronisation
models within Herwig
to assess sensitivity to hadronisation.

\subsection{BSM and new sectors}
\label{sec:herwig:bsm}
\herwig has long supported BSM physics at the level of the hard process
and decays, with models imported automatically through a UFO interface.
Recent developments aim to extend this to the rest of the
event.

\subsubsection{Generalised angular-ordered shower}

Searches increasingly target light new bosons, for which production by
radiation off SM particles is collinear-enhanced and cannot be neglected,
and may significantly modify kinematics expected from the hard-process
matrix element alone.
Ref.~\cite{Lee:2023hef} derives helicity-dependent
quasi-collinear splitting functions for all permitted splittings among
scalars, fermions and vector bosons, including CP-odd and chiral couplings,
which reproduce the known SM and SUSY splitting functions in the
appropriate limits.
The splittings are generated automatically from a UFO model by
\texttt{ufo2herwig},
so that BSM radiation is evolved alongside QCD, QED and electroweak~\cite{Masouminia:2021kne} radiation in a single shower.
The comparatively low computational cost of additional shower emissions makes this an efficient complement to fixed-order calculations, particularly when scanning model parameter space.
The implementation was validated against leading-order predictions from
\madgraph for the radiation of scalar ($H$) and vector ($W'$, $Z'$) bosons in
association with high-$p_\perp$ jets, at the LHC and at future hadron and lepton
colliders, and will be released in \herwig~7.4.

A first phenomenological application~\cite{Kim:2026mfk} considers a light
$Z'$ in the minimal $U(1)_{B-L}$ model, radiated within jets
and decaying to $\mu^+\mu^-$, with SM and BSM showers active simultaneously.
Shower-induced production populates a region with non-isolated dimuons
inside jets, which conventional isolated-lepton searches do not cover.

\subsubsection{Dark showers and dark hadronisation}

Confining hidden-valley sectors, in which dark quarks shower and hadronise
into dark hadrons that may decay back to the SM, lead to a variety of anomalous-jet
signatures.
Ref.~\cite{Kulkarni:2024okx} provides an implementation
of an angular-ordered dark shower
alongside a dark cluster-hadronisation model,
which will be included in \herwig~7.4.
The cluster model has been generalised
to act separately
on the SM and dark sectors, supporting
$SU(N_C)$ dark sectors with $2 \leqslant N_F \leqslant 9$ light or heavy dark-quark flavours.
Unlike in QCD, the dark-hadronisation parameters cannot be tuned to data;
predictions
are found to depend substantially on them.
At present dark-meson production is supported, with support for dark
baryons planned.

\subsection{Outlook}

\herwig 7.4, anticipated in early 2027, will feature many of the developments described above,
both breadthening and deepening the physics modelling available,
alongside algorithmic improvements intended to improve
the computational and statistical performance of the code.
In the longer term, the collaboration will continue to 
further the research programmes summarised in \cref{sec:herwig:status},
which will inform subsequent development of both the
perturbative and the non-perturbative modelling available.
\section{\pythia 8}
\noindent\textit{Contributor:} C.\ Bierlich, Lund University. For the \pythia collaboration.\\

\pythia 8 is a general-purpose Monte Carlo event generator for high-energy particle collisions, covering physics in $e^+e^-$, $ep$, $pp$, $pA$ and $AA$ collisions, as well as a growing range of applications beyond colliders. The main reference for the current \pythia 8.3 series remains Ref.~\cite{Bierlich:2022pfr}. This contribution covers developments entering \pythia 8.317 and 8.318 during the reporting period October 2025--October 2026. 

The Pythia collaboration currently consists of twelve active authors across Lund, Jyväskylä, Monash, Cincinnati, Glasgow, Fermilab and Aachen, supplemented by students and postdocs contributing to individual developments. During the reporting period, internal development moved to CERN GitLab. A substantial part of the work underpinning each release is less visible than the developments highlighted below, including the resolution of bug reports, the incorporation of user feedback and external code contributions. We regard this interaction with the user community as an important part of Pythia development and explicitly acknowledge external input to each release\footnote{We thank: Austin Batz, Andy Buckley, Gleb Chizhik, Ulrik Egede, Einar Elén, Silvia Ferrario Ravasio, Chloé Gaudu, Tucker Hwang, Volodymyr Kotlyar, Anna-Mari Levälampi, Alexander Neuwirth, Jan Offermann, Tanmay Pani, Are Raklev, Carl Rosenkvist, Anatoly Solomin, Junichi Tanaka and Wolfgang Waltenberger for their input going into \pythia 8.317 and 8.318.}.

\subsection{Physics updates}
\paragraph{Native NLO+PS DIS} A major physics addition during the year is the first fully internal NLO-accurate simulation in \pythia for a process involving a hadron beam, starting with neutral-current deep-inelastic scattering (DIS)~\cite{Helenius:2026odp}. This builds on earlier DIS-specific dipole-recoil studies and multi-jet merging in \pythia~\cite{Cabouat:2017rzi,Helenius:2024wjg}. The scattered lepton defines the Born variables $(x,Q^2)$, and these should therefore remain unchanged when the QCD shower is added. A recoil prescription that changes the scattered-lepton kinematics would therefore apply an NLO correction calculated at one Born phase-space point to another.

The new implementation uses a multiplicative matching strategy. The Born event rate is corrected to NLO, while the first QCD emission is corrected to the corresponding real-emission matrix element. The implementation works both with the default \pythia shower, using the appropriate dipole-recoil strategy, and with Vincia~\cite{Fischer:2016vfv}. The hard-process calculation has been validated against both POWHEG BOX and Sherpa~\cite{Alioli:2010xd,Sherpa:2019gpd}. Comparisons to HERA reduced-cross-section data show both improved agreement and reduced factorisation-scale uncertainty, while studies of EIC jet production show that the matching substantially reduces differences between the \pythia and Vincia showers.

Besides the immediate DIS application, this provides a first test case for moving more higher-order hard-process calculations directly inside \pythia, where process kinematics, shower evolution and matching can be handled consistently within one framework.

\paragraph{Toponium near the $t\bar t$ threshold}
Recent experimental studies in the $t\bar t$ threshold region~\cite{CMS:2025kzt,ATLAS:2026dbe} have motivated a new implementation of threshold effects in 
\pythia. The non-relativistic Green's-function description of heavy-top production dates back to 1990~\cite{Fadin:1990wx}, giving a unified treatment of Coulomb enhancement above threshold and pseudo-bound-state contributions below it. Related threshold studies at hadron colliders have also been carried out using complementary approaches~\cite{Hagiwara:2008df,Garzelli:2024uhe}. This formalism has now been revisited and reformulated for complete Monte Carlo event generation~\cite{Sjostrand:2026rcz}.

The implementation allows comparisons between ordinary continuum $t\bar t$ production, Cou\-lomb corrections and the full Green's-function treatment. The latter produces the characteristic enhancement around and below threshold. Spin information is propagated through the top decays, allowing predictions for experimentally accessible quantities such as angular correlations between the final-state leptons. This provides a fully exclusive event-generator description of the threshold region, from the modified production dynamics to correlated decay products.

\paragraph{Cosmic-ray cascades}
Over recent years, \pythia has extended its reach beyond traditional collider applications to more general hadronic interactions and cascades in matter. Earlier developments added interactions for a much wider range of incoming hadron species and energies \cite{Sjostrand:2021dal}, as well as the Angantyr model for proton--nucleus and nucleus--nucleus collisions~\cite{Bierlich:2018xfw}. The most recent work combines and extends these ingredients to allow complete cosmic-ray cascades to be simulated with \pythia~\cite{Lonnblad:2025ivw}.

Air showers require the incoming species and collision energy to change after essentially every interaction. Angantyr has therefore been extended to efficiently change beams and energies during a cascade, with particular attention paid to the lower-energy region. Secondary interactions from protons, pions, kaons, hyperons and other hadrons can consequently be followed from the initial high-energy collision down through the atmosphere. In parallel, the simpler and faster \texttt{PythiaCascade} model \cite{Sjostrand:2021dal} has been updated.

The two approaches give rather similar average hadron and muon shower evolution for proton-induced cascades. For nuclear primaries, a full Angantyr simulation of an iron nucleus also gives average shower profiles similar to those obtained with the conventional approximation of treating it as 56 independent nucleons, although the genuine nuclear treatment retains different event-by-event fluctuations. The developments allow \pythia to be used as a hadronic-interaction model for CORSIKA 8~\cite{Alameddine:2026cdo}, with related applications in general material-cascade simulations.

\subsection{Tuning efforts}
Several tuning efforts are currently in progress across \pythia. These include a systematic retuning of the total, elastic and diffractive cross-section models~\cite{Rasmussen:2018dgo}, with previously internal parameters exposed and uncertainties estimated; a renewed study of primordial-$k_\perp$ using Drell--Yan data over a wide range of collision energies; and the use of hadronisation reweighting for fast multi-parameter fits of the Lund string model, building on earlier parton-shower and fragmentation reweighting developments~\cite{Mrenna:2016sih,Bierlich:2023fmh,Assi:2025gog}. A common theme is to move towards faster, reproducible fits with quantified parameter uncertainties. Detailed results will be reported separately.

\subsection{Usage and user community}
During the year we also carried out a systematic study of how \pythia is used in the wider community~\cite{Bierlich:2026syi}. Combining bibliographic information from INSPIRE and arXiv and manual inspection, we identified 9,641 publications citing the \pythia 8 manuals since 2018, involving 47,295 unique authors. By publication count, the largest category is \texttt{hep-ph}, while experimental particle physics dominates when considering the number of individual authors. Usage extends considerably beyond the traditional collider-phenomenology categories.

Direct use by experimental and theory analyses remains the largest category, but there is also a large indirect ecosystem in which \pythia is embedded in another package or simulation framework before reaching the final user. We identified 73 such integrations, ranging from collider frameworks and specialised generators to detector and astroparticle applications. The same study finds \pythia citations in around 90\% of ATLAS, CMS and LHCb \texttt{hep-ex} publications in the analysed period. This indirect usage can make it difficult to reconstruct which generator version, configuration and external extensions entered a particular result, raising a provenance and reproducibility problem.

\subsection{Software infrastructure and community development}

Several developments during the year concern how \pythia is used and extended rather than the physics models themselves. Vistas provides an interactive browser-based visualisation of a \pythia event, allowing the hard process, parton shower, hadronisation and decays to be inspected separately, including details such as colour flow, beam remnants and multiparton interactions~\cite{Assi:2026xih}. Pythia-Contrib\footnote{See also: \url{https://contrib.pythia.org/}.} provides a complementary route for extending the generator~\cite{Assi:2026vsh}. Inspired by the \texttt{fastjet-contrib} ecosystem~\cite{Cacciari:2011ma}, user-written physics models and tools can live in independently maintained repositories while interfacing to \pythia through a standard plugin system. This allows specialised developments to be maintained independently of the core code base, with clearer versioning, provenance and academic credit. Finally, the collaboration has introduced an explicit policy for the growing use of LLM-based coding tools. Such tools are allowed in development, but responsibility remains with the human developer: contributed code must be understood by its author, and code review remains human-first. Together, these developments are part of an effort to make Pythia more accessible to users and external developers without giving up maintainability and responsibility for the core generator.

\subsection{Outlook}

At the time of writing, no \pythia~9 release is planned, and development continues within the \pythia~8.3 series. The NLO+PS matching scheme for neutral current DIS is being extended to charged-current DIS, Drell--Yan and gluon-fusion Higgs production, and for top-threshold, ongoing work is extending the angular-correlation framework to the full process. Ongoing cosmic-ray developments are closely connected to the soft-QCD efforts described below.

In parton showers this includes development of Apollo~\cite{Preuss:2024vyu}, with the aim of completing its development in the near term, and continued development of Vincia, including sector showers~\cite{Brooks:2020upa}. Since \pythia 8.316, Dire~\cite{Hoche:2015sya} is no longer distributed as an internal shower. Hadronisation work includes the StringSpinner interface through the plugin framework~\cite{Kerbizi:2021pzn,Kerbizi:2023cde}, improved treatment of junction fragmentation building on earlier developments~\cite{Sjostrand:2002ip,Bierlich:2023okq,Altmann:2024odn}, extension of rope hadronisation into nuclear collisions \cite{Bierlich:2022ned,Bierlich:2026zls}, and further expansion of the reweighting machinery, including baryon-production mechanisms. Recent studies of string closepacking and its effect on strangeness and baryon production provide another line of ongoing hadronisation development~\cite{Altmann:2025afh}. The several topical tuning projects described above may eventually be combined into a new global and, importantly, reproducible \pythia tune.

On the code software-infrastructure side, further development of the plugin ecosystem will be guided by user feedback. Other priorities for the coming year include restructuring the infrastructure for implementing new fragmentation models, inspired by the existing parton-shower framework; overhauling the  event-weight bookkeeping to retain and consistently combine weights from increasingly complex reweighting methods; and updating the four-vector classes to improve numerical precision \cite{Bierlich:2026kud}.

\pythia development continues to sit at the intersection between physics modelling, scientific software and experimental requirements. The range of developments described here, from internal NLO calculations through cosmic-ray cascades to software infrastructure, reflects that breadth. The long-term sustainability of these efforts remains a challenge: development and maintenance are primarily supported through individual research grants rather than funding directed towards the project as a whole. Continued interaction with experimental users is therefore important not only for deciding which physics developments matter, but also for maintaining \pythia as a reliable piece of shared simulation infrastructure.

\section{\sherpa~3}
\vspace{-1em}
\noindent\textit{Contributor:} E.~Bothmann, CERN. For the \sherpa collaboration.\\

\sherpa is a general-purpose event generator for the automated simulation
of fully differential events in high-energy particle collisions.
Its perturbative modules comprise the tree-level matrix-element generators
\comix~\cite{Gleisberg:2008fv} and \amegic~\cite{Krauss:2001iv},
S-MC@NLO matching~\cite{Hoeche:2011fd,Hoche:2012tae,Hoeche:2012fm,Hoeche:2013mua},
multi-jet merging at LO~\cite{Krauss:2002up,Lonnblad:2001iq,Hoeche:2009rj}
and NLO~\cite{Hoche:2010kg,Hoeche:2012yf,Gehrmann:2012yg,Hoeche:2014rya},
fixed-order NLO electroweak (EW) corrections~\cite{Schonherr:2017qcj,Biedermann:2017yoi}
and their approximate inclusion in particle-level simulations through the EW$_\text{virt}$~\cite{Kallweit:2015dum,Gutschow:2018tuk}
and EW$_\text{sud}$~\cite{Bothmann:2020sxm,Bothmann:2021led} schemes,
the Catani--Seymour dipole shower~\cite{Schumann:2007mg},
and the \alaric parton shower~\cite{Herren:2022jej,Assi:2023rbu,Hoche:2024dee},
which is NLL accurate, has recently been extended to include spin correlations~\cite{Hoche:2025anb}
and to NLO matching and multi-jet merging~\cite{Hoche:2025gsb},
and will succeed the Catani--Seymour shower as the default in a future release.
These are complemented by the cluster hadronisation model \ahadic~\cite{Winter:2003tt,Chahal:2022rid},
an interface to the Lund string model of \pythia~\cite{Bierlich:2022pfr},
a colour-reconnection model~\cite{Sherpa:2024mfk},
a multiple-parton-interaction (MPI) model of Sjöstrand--van Zijl type~\cite{Sjostrand:1987su,DeRoeck:2005sqi},
hadron and $\tau$ decays with spin correlations~\cite{Siegert:2006xx,Laubrich:2006aa},
and the YFS resummation of QED radiation~\cite{Schonherr:2008av,Krauss:2022ajk}.
Perturbative variations, e.g.\ of the renormalisation and factorisation scales,
the PDFs and the strong coupling, are evaluated on the fly
through an event-by-event reweighting~\cite{Bothmann:2016nao}.
The main reference for the current \sherpa~3 series is Ref.~\cite{Sherpa:2024mfk},
which builds on Refs.~\cite{Gleisberg:2003xi,Gleisberg:2008ta,Sherpa:2019gpd}.
The code is fully open source and developed publicly on GitLab,
and the current bugfix release of the ``Erebus'' series is \sherpa~3.0.5.
Between October 2025 and September 2026, code contributions to release branches
were made by about sixteen authors across Germany, Poland, Switzerland, the UK and the US,
complemented by important contributions and feedback from our external collaborators and users.
The following sections summarise selected developments
during roughly this reporting period.

\subsection{Photon-induced processes}
In addition to hadronic collisions, the LHC also provides access
to photon-induced processes through quasi-real photons radiated
coherently by the incoming protons or nuclei.
An automated framework for the simulation of photon-induced processes
in proton and nucleus collisions has now been presented~\cite{Krauss:2026dnq}.
The photon flux is computed in the equivalent-photon approximation,
using form factors
that account for the finite size of the emitters
and retaining the full impact-parameter dependence.
Higher-order EW corrections are automatically included, 
either at fixed-order NLO EW accuracy or through the YFS resummation
of soft-photon emissions to all orders.
The framework has been validated with ATLAS measurements of exclusive
muon-pair production in $pp$ and Pb+Pb collisions,
and predictions are provided for $\gamma\gamma\to W^+W^-$
and $\gamma\gamma\to\tau^+\tau^-$.
The latter is of particular interest in view of
a recent ATLAS measurement in Pb+Pb collisions~\cite{ATLAS:2026wrz},
which provides a competitive probe of the anomalous magnetic moment of the $\tau$ lepton.

In a complementary study, which is currently in preparation,
the framework is applied to photonuclear jet production,
for which ATLAS has published triple-differential measurements
in ultra-peripheral Pb+Pb collisions~\cite{ATLAS:2024mvt}.
In addition to direct photon interactions, resolved contributions
require photon PDFs, making these data sensitive to both nuclear and photon parton densities.
Preliminary predictions use the nNNPDF3.0 set~\cite{AbdulKhalek:2022fyi}
for the nucleus and the new \VALO~\cite{Chithirasreemadam:2026xqy} and \PLgamma~\cite{Buckley:2026tbf} sets for the photon.
NLO-matched predictions are expected to enable these data to provide additional constraints on nuclear and photon PDFs.

\subsection{Resonance-aware parton showers and matching}
A recurring theme of the past year's developments is the consistent treatment
of intermediate resonances in parton showers and NLO matching.
Standard dipole-like recoil schemes may change the virtuality
of a decaying massive particle, such as the top quark,
when an emission is generated,
which in turn distorts the shape of the resonance
and spoils the cancellation between the infrared subtraction terms
and the shower approximation.
For the \alaric shower,
building on its recent extension to NLO matching and multi-jet merging~\cite{Hoche:2025gsb},
this has been addressed in Ref.~\cite{Hoche:2026dup}.
The freedom in its global recoil scheme,
which is central to achieving NLL accuracy,
is exploited to preserve the resonance masses,
and the soft-gluon radiation pattern off colour charges connected through a resonance
is modelled by width-aware splitting kernels, following Ref.~\cite{Orr:1994ar}.
This enables the NLO-accurate simulation of $e^+e^-\to W^+W^-b\bar{b}$
above and near the top-quark pair-production threshold,
including finite-width effects beyond the Breit--Wigner structure,
with potential applications to template fits at future electron--positron colliders such as FCC-ee.
The next step is an automated identification of resonances for arbitrary processes.

For the Catani--Seymour dipole shower,
Ref.~\cite{Flower:2026lui} presents the first automated matching
of NLO QCD+EW calculations to an interleaved QCD+QED parton shower,
using the MC@NLO method.
In the presence of resonances, spectators absorbing the recoil across a resonance
and negative splitting kernels can lead to large spurious higher-order corrections.
A resonance-aware modification of the MC@NLO algorithm addresses these issues,
and it is now available for neutral-current Drell--Yan production,
$q\bar{q}\to e^+e^-$, while its extension to charged-current production,
$q\bar{q}'\to e^-\bar{\nu}_e$, is in preparation.
Future work will automate the identification of resonances
and the construction of the corresponding resonance-aware dipoles,
and extend the method to processes with multiple resonances.

\subsection{Transferring higher precision to event generation}
Analytic and fixed-order calculations often exceed the precision of Monte Carlo event generators,
but generally lack the fully exclusive description required for realistic event simulation.
Reference~\cite{Assi:2025ibi} proposed to combine the two
using Jaynes' maximum entropy principle~\cite{Jaynes:1957zza,Jaynes:1957zz}.
Given a set of moments $t_j$ of basis functions $g_j$ of one or several observables,
computed with the precision calculation,
one constructs the event-level distribution $p(\Phi)$
that is closest to the Monte Carlo prior $q(\Phi)$
in the sense of the Kullback--Leibler divergence,
subject to the constraint that it reproduces these moments.
The solution to this information-theoretic optimization problem
is a strictly positive local event weight
$p(\Phi) = q(\Phi)\,w(\Phi)$ with
$w(\Phi) \propto \exp\bigl[\sum_j \lambda_j g_j(\Phi)\bigr]$~\cite{Assi:2025ibi,Assi:2026tfh}.
The information encoded in the moments of the precision calculation, including the associated uncertainties,
can thus be propagated directly into a fully exclusive event sample.

In Ref.~\cite{Assi:2026tqz}, this method has been applied
to Drell--Yan lepton-pair production from low to high transverse momentum.
The theory input combines the N$^3$LO calculation of Ref.~\cite{Neumann:2022lft}
with approximate N$^4$LL$'$ resummation, building on Ref.~\cite{Ju:2021lah},
and a Collins--Soper kernel extracted from continuum-extrapolated lattice QCD
results~\cite{Avkhadiev:2023poz,Avkhadiev:2024mgd}.
The moments are computed for basis functions of the scaled transverse momentum
$r_\perp = q_\perp/m_{\ell\ell}$ and the lepton acoplanarity
$\phi_\text{acop} = \pi - \Delta\phi_{\ell\ell}$,
and the reweighting is switched off smoothly between
$q_\perp = \qty{120}{\GeV}$ and \qty{200}{\GeV},
where the statistical uncertainty of the theory calculation reaches the size of the correction.
As a prior we use a \sherpa~3 multi-jet merged sample, which combines
$pp\to e^+e^- + 0,1,2j$ at NLO and $3,4,5,6j$ at LO,
with the tree-level multi-jet contributions generated efficiently with \pepper~\cite{Bothmann:2023gew},
and with approximate EW corrections included.
Before reweighting, the prior deviates from the theory input by \qty{6}{\percent} in a typical bin
and by up to \qty{40}{\percent}; after reweighting, the deviation is \qty{2}{\percent} in a typical bin
and never exceeds \qty{7}{\percent},
while the effective sample size remains practically unchanged.
A similar improvement is found for a \powhegbox+\pythia~8 prior~\cite{Alioli:2010xd,Bierlich:2022pfr}.
The reweighting acts only on $q_\perp$ and $\phi_\text{acop}$,
leaving the individual event kinematics unchanged and retaining the multi-jet merged description of jet production in the prior.
Observables such as the jet multiplicity or the leading-jet transverse momentum,
which at high transverse momentum are dominated by final states with two to six jets,
retain the accuracy of the multi-jet merged simulation.
The calculation of the event weights is publicly available.\footnote{%
See \url{https://github.com/benleo12/MomEntER_DY}.}

\subsection{Tuning and reweighting of model parameters}
The calibration of the non-perturbative models has seen two methodological developments.
In Ref.~\cite{Iskauskas:2026rxi}, History Matching with Bayes Linear emulators
has been applied for the first time to the calibration of hadronisation models,
namely to \ahadic and to the Lund string model through the interface to \pythia.
Rather than identifying a single best-fit point with ellipsoidal uncertainties,
the method iteratively restricts the parameter space
to regions that are plausible given experimental data.
The result is an ensemble of plausible parameter points,
which provides a representation of parameter uncertainties
that can capture multi-modal solutions a conventional tuning strategy can miss.

In addition, the on-the-fly event reweighting has been extended
to parameters of the underlying-event and colour-reconnection models~\cite{Pabst:2026pwv}.
Parameter variations are encoded in event weights computed alongside the nominal event,
such that a single simulation run yields predictions for many parameter points.
This allows for a resource-efficient evaluation of model-parameter variations,
with applications in tuning, uncertainty quantification and sensitivity studies.
A corresponding reweighting of the cluster hadronisation model is under development.
Together, these capabilities aim to enable the propagation of non-perturbative parameter uncertainties
as captured by the History Matching ensembles discussed above.
Once this final piece is in place,
\sherpa event samples will be almost completely reweightable,
from scale and PDF variations at the hard scale
all the way down to the non-perturbative modelling.
We expect this to become a crucial capability
for providing fast and reliable uncertainty estimates at the HL-LHC.

Beyond the non-perturbative models,
the on-the-fly reweighting has also been extended
to the coupling parameters of UFO models~\cite{Forster:2026aa}.
This is particularly well suited for effective-field-theory studies,
where the Wilson coefficients can be efficiently scanned in a single run,
and has been used to constrain anomalous quartic gauge couplings
in electroweak $\gamma\gamma+$ jet production at the LHC.

\subsection{QED for low-energy experiments}
The hadronic vacuum polarisation entering the muon anomalous magnetic moment
can be extracted either from $e^+e^-\to\text{hadrons}$ cross sections
or from the space-like running of $\alpha$, as proposed by MUonE~\cite{MUonE:2016hru}.
Both approaches require QED corrections to be controlled at the per-mille level or better.
\sherpa's YFS resummation~\cite{Krauss:2022ajk} has been extended
towards a fully automated differential NNLO EW generator for lepton colliders~\cite{Price:2025fiu},
and applied to $\mu^\pm e^-\to\mu^\pm e^-$ scattering at MUonE~\cite{Price:2025pru},
where the all-order resummation of soft and soft-collinear logarithms
is matched to the complete NLO and dominant NNLO corrections.
Building on this, \acraic~\cite{Price:2026qop} automates QED resummation at the amplitude level,
combining exact fixed-order matrix elements with all-order soft-photon exponentiation
and retaining the interference between initial- and final-state radiation.
Its first low-energy application is $e^+e^-\to\pi^+\pi^-(\gamma)$~\cite{Delorme:2026qbm},
including the complete one-loop corrections with initial--final boxes,
the one-loop correction to single-photon emission and the two-loop photonic vertices.
This treatment has since been extended to the exclusive production of mesons~\cite{Earnshaw:2026sad},
using hadronic currents and form factors fitted to data
for $K\bar{K}$, $3\pi$~\cite{Czyz:2005as}, $4\pi$ and $\eta\pi^+\pi^-$ final states,
as well as for $P\gamma$ final states with a pseudoscalar meson $P=\pi^0,\eta,\eta'$,
with initial-state corrections at $\mathcal{O}(\alpha^2)$ for every channel.
These predictions contribute to the effort of the RadioMonteCarLow~2 working group~\cite{Aliberti:2024fpq}
to bring the Monte Carlo tools for low-energy hadronic cross sections
to the precision of current and upcoming measurements.

\subsection{Further developments}
Other recent developments and applications of \sherpa include a comparison study of polarised $ZZ$ production
and decay at the LHC~\cite{Carrivale:2025mjy},
the extension of polarised cross sections to loop-induced processes
at LO and LO matched to the parton shower, based on polarised amplitudes from \recola~\cite{Hoppe:2026fge},
support for \sherpa in the HEPTAPOD framework for agentic HEP workflows~\cite{Menzo:2025cim},
resummed and matched predictions for heavy-flavour jet angularities~\cite{Ghira:2026vzw},
a decomposition of QCD splitting functions into scalar dipole radiators
and pure splitting remainders up to second order in the strong coupling~\cite{Campbell:2025lrs},
and a local infrared subtraction method for NNLO QCD calculations
in colour-singlet decays~\cite{Campbell:2026aqe}.

\subsection{Upcoming releases}
Two further releases in the \sherpa~3 ``Erebus'' series are planned at the time of writing.
\sherpa~3.0.6 is a bugfix release, which also contains some quality-of-life improvements.
The next feature release, \sherpa~3.1.0, will make many of the developments
described above available to users.
We plan to include the extended support for photon-induced processes,
QCD+EW MC@NLO matching with the QED shower, the maximum-entropy reweighting,
and the reweighting of underlying-event and colour-reconnection parameters, together with an improved tune.
In addition, the release will provide parton-level event input and output in the HDF5 format
and integration with the hardware-accelerated parton-level event generator \pepper.
The pilot-run strategy~\cite{Bothmann:2022thx}
will be extended to support a faster one-loop provider during the pilot run,
improving the efficiency of unweighted event generation when unweighting efficiencies are low.

Further physics developments include MPI support for additional incoming hadron types,
reggeon and pomeron beam spectra for diffractive jet production,
and improved instanton cross sections.
With this release, C++17 will become the new minimum language standard.

\section{CEDAR tools}
\noindent\textit{Contributor:} T.\ Procter, Jagiellonian University, Krak\'ow. For the CEDAR tools.\\

\noindent The CEDAR tools sit at several points of the event-generation and interpretation chain. Parton distribution functions are supplied by \lhapdf{}~\cite{Buckley:2014ana}, while \rivet{}~\cite{Bierlich:2024vqo} preserves analysis logic, with newcomers \agentrivet{}~\cite{Costa:2026oew} and \petrifyml{}~\cite{Buckley:2025pqk} supporting this mission. Histograms and statistics are handled by \yoda{}~\cite{Buckley:2023xqh}, with \professor{}~\cite{Buckley:2009bj} and \contur{}~\cite{CONTUR:2025yis} turning the resulting predictions into tunes and constraints on new physics, respectively. First developed in 2006, \rivet{} celebrated its 20th anniversary in 2026, with a dedicated developer and user workshop held in Craobh Haven in May.

\subsection{\rivet{} and \yoda{}}

Following their initial release, \rivet{}~4 and \yoda{}~2 have become the established versions across the ecosystem. Downstream tools have followed: for example, \contur{}~3 requires them. The last year (October 2025--October 2026) brought six new patch releases (\rivet{} 4.1.2--4.1.4, \yoda{} 2.1.2--2.1.4).

On the usability side, analyses can now be configured in bulk, events can be read directly from Python, the \yoda{} API returns NumPy arrays, and the analysis metadata follow the HEPData analysis-JSON schema. Searches benefit from improved detector emulation: the missing-transverse-momentum significance can now be computed object-by-object using ATLAS Run-2 resolution maps, more $p_\mathrm{T}$-dependent $b$-tagging efficiency functions are available, and the ATLAS Run-2 muon working points have been added.

The analysis library grew from 2024 to 2057 routines over the period October 2025 -- October 2026. Among the additions is the first proton--oxygen routine~\cite{ATLAS:2026xcm}, part of a growth in Run-3 routines from one to five~\cite{ATLAS:2026xcm,ATLAS:2023dew,FASER:2024ref,CMS:2024hey,CMS:2026jnt}. Older data are not forgotten either: three H1 analyses~\cite{H1:1996kfw,H1:1997hbl,H1:1998rpm} were ported from \hztool{}~\cite{Bromley:1995np} through an MCnet studentship.

\begin{figure}[htb]
  \centering
  \includegraphics[width=0.75\textwidth]{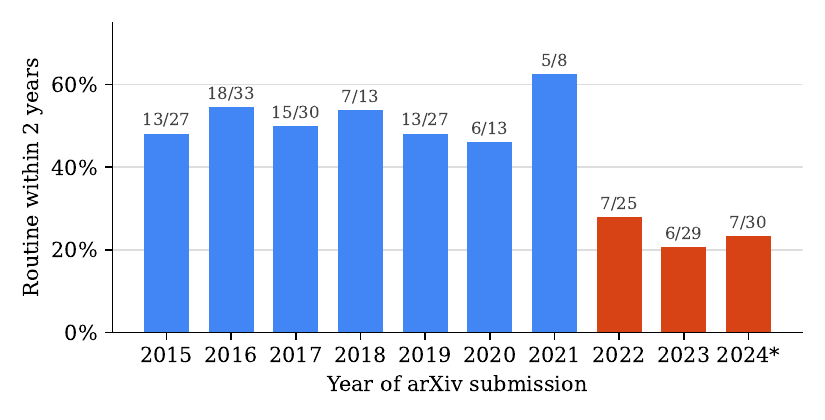}
  \caption{Fraction of ATLAS measurements, by year of arXiv submission, for which a \rivet{} routine was merged within 24 months of submission. The papers are taken from the \rivet{} coverage page~\cite{RivetCoverage} as generated on 14 September 2026: measurements only (no searches or heavy-ion results) that either already have a routine or are flagged as wanted, with papers marked as low priority or out of scope left out. A routine's merge date is its first appearance in the \rivet{} git history. Only papers that had a full 24-month window by the page date are counted, which is why the 2024* bar includes only papers submitted January--September 2024. The label on each bar gives the number of papers with a routine over the number considered, and orange marks submissions from 2022 onwards.}
  \label{fig:cedar-coverage}
\end{figure}

Coverage nevertheless remains a major problem: only about 40\% of LHC measurements tagged as `wanted' have a public routine~\cite{Costa:2026oew}. ATLAS has the best coverage rate of the four major LHC experiments, yet as Figure~\ref{fig:cedar-coverage} shows, about half of its measurements submitted before 2022 gained a routine within two years, compared with roughly a quarter of those submitted in 2022--2024. The \agentrivet{} toolkit, described below, offers a promising approach to reducing the human effort required for analysis implementation, potentially helping to address this growing coverage gap.

\paragraph{ML-dependent analyses and \petrifyml{}} Routines can evaluate neural networks through ONNX Runtime~\cite{onnxruntime} (which will become a strict dependency from \rivet{} 4.2). In 2026, the number of such routines rose from one to six~\cite{ATLAS:2022ihe,ATLAS:2022hnn,ATLAS:2024xcs,ATLAS:2026xuq,ATLAS:2026ojf,CMS:2026jnt}, and they now include measurements as well as searches. A good example is the ATLAS inclusive $W\gamma$ measurement~\cite{ATLAS:2026xuq}, which unfolds two NN-based optimal observables, each sensitive to one CP-odd dimension-6 operator. Because every input to the networks has a particle-level equivalent, the networks can be evaluated directly in the \rivet{} routine, and the results reproduce those of the analysis. The networks were, however, only available in the lwtnn format, so \petrifyml{}~\cite{Buckley:2025pqk} was used to convert them to ONNX; version~2.1 of the tool can also convert TMVA, LightGBM/XGBoost and scikit-learn models, either to ONNX or to standalone C++ and Python code. Running these models at scale also showed that ONNX Runtime, by default, claims the whole node for every session. Since \rivet{} 4.1.4, each ONNX Runtime session uses a single thread by default, improving the performance of the released ONNX routines up to a factor $2.4$ on HPC systems, with speed-ups exceeding two orders of magnitude observed for transformer-sized models.

\paragraph{\rivet{} 4.2.}

\rivet{} 4.2.0, targeted for release by the end of 2026, is expected to address a long-standing request from experimental users: incorporating experimental primary-particle definitions into analysis fiducial selections. Primary particles are identified by a lifetime-aware walk over the event record, using species lifetimes $c\tau_0$ from PDG data, so minimum-bias and underlying-event analyses no longer need special lifetime cut-offs in the generator. Since this walk is slower than the usual selection on final-state status, the feature is opt-in. The same development adds lifetime and displacement information (\texttt{ctau0}, \texttt{d0}, \texttt{z0}, \texttt{Lxy}, production and decay radii, \ldots) to particles and to the \texttt{Cuts} system, laying the groundwork for long-lived-particle searches in \rivet{}.

Further features in the pipeline are Frixione-cone photon isolation, more flexible histogram groups, slimmed event formats, and Zenodo DOIs that make individual analysis routines citable. Alongside this, \yoda{}~2.2 will add a Python plotting interface that draws plots directly rather than generating scripts, together with reworked style sheets and binomial uncertainties on ratios.

\subsection{The wider toolbox}

\paragraph{\agentrivet{}}~\cite{Costa:2026oew} joined the CEDAR family in June 2026 to help close the analysis coverage gap described above. Given an arXiv identifier, a team of LLM agents gathers the paper together with its HEPData and INSPIRE records, writes a structured summary of the analysis and a draft C++ routine, and then reviews the draft for code quality and physics fidelity; every intermediate step is kept so that the result can be audited. The two case studies, on CMS dijet event shapes~\cite{CMS:2026uit} and ATLAS $W\gamma$~\cite{ATLAS:2026xuq}, are encouraging: every model tried reconstructed the standard observables correctly, at a cost of about USD~1--2 per routine, and most of the mistakes that remained came from ambiguities in the papers themselves. The NN observables could not be attempted, as the models were not yet public at the time. Future developments will focus on automating additional stages of the workflow, including compilation and validation of generated routines, alongside the development of a benchmarking suite to quantify differences between LLMs and track their capabilities as the model landscape evolves. These efforts aim to make LLM-assisted analysis preservation a practical and scalable complement to manual implementation.

\paragraph{\contur{}~3}~\cite{CONTUR:2025yis} asks whether a new-physics model would already have `shown up' in the measurements preserved in \rivet{}. Signal events are generated and run through the \rivet{} routines, and the resulting contributions, added to the Standard Model expectation, are compared bin by bin with the published particle-level data. This allows parameter points to be constrained or excluded using existing measurements, without requiring dedicated searches for the corresponding signals. Because the measurements are not designed around any particular model or process, they can provide complementary sensitivity in regions of parameter space that are less well covered by dedicated searches. Version~3 makes SM predictions the default background and includes experimental correlations; it also offers HL-LHC projections, GAMBIT interoperability and a signal-strength fit via Spey~\cite{Araz:2023bwx}. Release 3.1.4 added the first Run-3 and the first ONNX-based analyses, as well as an SM prediction for CMS high-mass Drell--Yan built from ATLAS open MC samples~\cite{LHCREIWGOpenEventGenerationTaskForce:2026dvu}. Recent studies using \contur{} span a wide range of models: quark--lepton~\cite{Butterworth:2025ttw} and matter~\cite{Brettell:2026qqv} unification, axion-like particles coupling to tops and gluons~\cite{Butterworth:2025szb}, the Plan~B $Z'$~\cite{Allanach:2026yst}, composite dark matter with vector-like quarks~\cite{Cornell:2026nla}, and a GAMBIT electroweakino global fit~\cite{Athron:2026epb}.

\paragraph{\professor{}}~\cite{Buckley:2009bj} is a (polynomial) surrogate-based tool for MC generator tuning, used by multiple phenomenology and experimental tuning teams. Against a backdrop of renewed activity in Monte Carlo generator tuning, \professor{} had six releases (2.5.4--2.5.9) in the year October 2025 -- October 2026. These let users choose their own start points, sample parameter points efficiently within an $n$-ball, modify per-bin uncertainties, filter out bins that the surrogate model cannot reach, and draw two-dimensional goodness-of-fit maps. Looking ahead, support for multiple named uncertainty sources per bin will make covariance matrices and correlated $\chi^2$ fits possible; MultiNest sampling and surrogate-accuracy estimates are planned for compatibility with history matching~\cite{Iskauskas:2026rxi}; and a JAX core will make \professor{} fully pip-installable.

\paragraph{\lhapdf{}}~\cite{Buckley:2014ana} version 6.5.6 speeds up grid lookup and the Fortran interface, and 47 PDF sets were added over the year, mostly polarised PDFs and fragmentation functions. The next step is to go beyond longitudinal nucleon PDFs: configurable interpolation measures will accommodate pion and photon PDFs, fragmentation functions and nuclear corrections, while higher-dimensional interpolation will open the way to TMDs and GPDs.

\section{Conclusion}

The developments documented in this inaugural MCnet status report demonstrate the breadth of ongoing efforts to improve the accuracy, efficiency and versatility of Monte Carlo event generators and related tools.
Progress in physics modelling is increasingly intertwined with advances in computational methods and software infrastructure, while developments in analysis preservation and interpretation help ensure that experimental measurements can be fully exploited in light of future theoretical advances.
Meeting the demands of the HL-LHC and preparing for future colliders will require sustained efforts across all these areas, supported by close collaboration between generator developers, experimental collaborations and the wider research software community.
Through this series of reports, we aim to document this collective progress, highlight emerging challenges and provide a reference for the evolving capabilities and priorities of the MCnet community.

\section*{Acknowledgements}

We gratefully acknowledge the support of the LHC Physics Centre at CERN (LPCC) and the role of its Monte Carlo Working Group in fostering dialogue between the event-generator developers and the experimental community. We also thank the wider user and developer communities for their continued engagement, feedback, validation efforts and software contributions, which are invaluable to the development and improvement of the tools covered in this report.

\noindent CB acknowledges financial support from Vetenskapsrådet contract no. 2023-04316.

\noindent DM is supported by the Eric \& Wendy Schmidt Fund for Strategic Innovation through the CERN Next Generation Triggers project under grant agreement number SIF-2023-004.

\noindent T.P.\ acknowledges support from grant CHIST-ERA 2022/04/Y/ST2/00186 (National Science Centre, Poland).

\noindent JW thanks his \herwig co-authors for many useful discussions and for their collaboration,
and in particular Andreas Papaefstathiou and Nicholas Baldonado for sharing preliminary results from~\cite{Baldonado:2026PolarizedDISPheno}.
JW is supported by the National Science Centre, Poland,
under OPUS grant no.\ 2025/57/B/ST2/04034.





\bibliography{references.bib}

@article{Argyropoulos:2026dte,
    author = "Argyropoulos, Spyros and others",
    title = "{Physics Simulation with MadGraph7}",
    eprint = "2612.27381",
    archivePrefix = "arXiv",
    primaryClass = "hep-ph",
    reportNumber = "IRMP-CP3-26-42, COMETA-2026-50, IFJPAN-IV-2026-28, TIF-UNIMI-2026-16, MLQC4FC-2026-0013, MCNET-26-40",
    month = "12",
    year = "2026"
}

@article{Frederix:2026lml,
    author = "Frederix, Rikkert and Hirschi, Valentin and Huber, Lucien and Iravanian, Shahriar and Ruijl, Ben and Vitos, Timea",
    title = "{pyAmpliCol: fast tree-level matrix elements}",
    eprint = "2610.10729",
    archivePrefix = "arXiv",
    primaryClass = "hep-ph",
    month = "10",
    year = "2026"
}

@article{Bierlich:2022pfr,
    author = "Bierlich, Christian and others",
    title = "{A comprehensive guide to the physics and usage of PYTHIA 8.3}",
    eprint = "2203.11601",
    archivePrefix = "arXiv",
    primaryClass = "hep-ph",
    reportNumber = "LU-TP 22-16, MCNET-22-04, FERMILAB-PUB-22-227-SCD",
    doi = "10.21468/SciPostPhysCodeb.8",
    journal = "SciPost Phys. Codeb.",
    volume = "2022",
    pages = "8",
    year = "2022"
}

@article{Helenius:2026odp,
    author = "Helenius, Ilkka and Laulainen, Joni O. and Preuss, Christian T.",
    title = "{Multiplicative matching of neutral current deep-inelastic scattering processes at next-to-leading order in PYTHIA 8}",
    eprint = "2605.00502",
    archivePrefix = "arXiv",
    primaryClass = "hep-ph",
    reportNumber = "P3H-26-033, MCNET-26-08, TTK-26-13",
    month = "5",
    year = "2026"
}

@article{Cabouat:2017rzi,
    author = {Cabouat, Baptiste and Sj{\"o}strand, Torbj{\"o}rn},
    title = "{Some Dipole Shower Studies}",
    eprint = "1710.00391",
    archivePrefix = "arXiv",
    primaryClass = "hep-ph",
    reportNumber = "MCNET-17-14, LU-TP-17-28",
    doi = "10.1140/epjc/s10052-018-5645-z",
    journal = "Eur. Phys. J. C",
    volume = "78",
    number = "3",
    pages = "226",
    year = "2018"
}

@article{Helenius:2024wjg,
    author = "Helenius, Ilkka and Laulainen, Joni O. and Preuss, Christian T.",
    title = "{Multi-jet production in deep inelastic scattering with Pythia}",
    eprint = "2410.20950",
    archivePrefix = "arXiv",
    primaryClass = "hep-ph",
    doi = "10.1007/JHEP05(2025)153",
    journal = "JHEP",
    volume = "05",
    pages = "153",
    year = "2025"
}

@article{Fischer:2016vfv,
    author = "Fischer, Nadine and Prestel, Stefan and Ritzmann, Mathias and Skands, Peter",
    title = "{Vincia for Hadron Colliders}",
    eprint = "1605.06142",
    archivePrefix = "arXiv",
    primaryClass = "hep-ph",
    reportNumber = "COEPP-MN-16-11, MCNET-16-13, SLAC-PUB-16529, NIKHEF-2016-020",
    doi = "10.1140/epjc/s10052-016-4429-6",
    journal = "Eur. Phys. J. C",
    volume = "76",
    number = "11",
    pages = "589",
    year = "2016"
}

@article{Alioli:2010xd,
    author = "Alioli, Simone and Nason, Paolo and Oleari, Carlo and Re, Emanuele",
    title = "{A general framework for implementing NLO calculations in shower Monte Carlo programs: the POWHEG BOX}",
    eprint = "1002.2581",
    archivePrefix = "arXiv",
    primaryClass = "hep-ph",
    reportNumber = "DESY-10-018, SFB-CPP-10-22, IPPP-10-11, DCPT-10-22",
    doi = "10.1007/JHEP06(2010)043",
    journal = "JHEP",
    volume = "06",
    pages = "043",
    year = "2010"
}

@article{Sherpa:2019gpd,
    author = "Bothmann, Enrico and others",
    collaboration = "Sherpa",
    title = "{Event Generation with Sherpa 2.2}",
    eprint = "1905.09127",
    archivePrefix = "arXiv",
    primaryClass = "hep-ph",
    reportNumber = "FERMILAB-PUB-19-218-T, SLAC-PUB-17433, IPPP/19/42, MCNET-19-11",
    doi = "10.21468/SciPostPhys.7.3.034",
    journal = "SciPost Phys.",
    volume = "7",
    number = "3",
    pages = "034",
    year = "2019"
}

@article{CMS:2025kzt,
    author = "Hayrapetyan, Aram and others",
    collaboration = "CMS",
    title = "{Observation of a pseudoscalar excess at the top quark pair production threshold}",
    eprint = "2503.22382",
    archivePrefix = "arXiv",
    primaryClass = "hep-ex",
    reportNumber = "CMS-TOP-24-007, CERN-EP-2025-061",
    doi = "10.1088/1361-6633/adf7d3",
    journal = "Rept. Prog. Phys.",
    volume = "88",
    number = "8",
    pages = "087801",
    year = "2025"
}

@article{ATLAS:2026dbe,
    author = "Aad, Georges and others",
    collaboration = "ATLAS",
    title = "{Observation of a cross-section enhancement near the $t\bar{t}$ production threshold in $\sqrt{s}=13$ TeV $pp$ collisions with the ATLAS detector}",
    eprint = "2601.11780",
    archivePrefix = "arXiv",
    primaryClass = "hep-ex",
    reportNumber = "CERN-EP-2026-002",
    doi = "10.1088/1361-6633/ae60a0",
    journal = "Rept. Prog. Phys.",
    volume = "89",
    number = "5",
    pages = "057801",
    year = "2026"
}

@article{Fadin:1990wx,
    author = "Fadin, Victor S. and Khoze, Valery A. and Sjöstrand, T.",
    title = "{On the Threshold Behavior of Heavy Top Production}",
    reportNumber = "CERN-TH-5687-90",
    doi = "10.1007/BF01614696",
    journal = "Z. Phys. C",
    volume = "48",
    pages = "613--622",
    year = "1990"
}

@article{Hagiwara:2008df,
    author = "Hagiwara, Kaoru and Sumino, Yukinari and Yokoya, Hiroshi",
    title = "{Bound-state Effects on Top Quark Production at Hadron Colliders}",
    eprint = "0804.1014",
    archivePrefix = "arXiv",
    primaryClass = "hep-ph",
    reportNumber = "KEK-TH-1231, TU-811, CERN-PH-TH-2008-045",
    doi = "10.1016/j.physletb.2008.07.006",
    journal = "Phys. Lett. B",
    volume = "666",
    pages = "71--76",
    year = "2008"
}

@article{Garzelli:2024uhe,
    author = "Garzelli, M. V. and Limatola, G. and Moch, S. -O. and Steinhauser, M. and Zenaiev, O.",
    title = "{Updated predictions for toponium production at the LHC}",
    eprint = "2412.16685",
    archivePrefix = "arXiv",
    primaryClass = "hep-ph",
    reportNumber = "CERN-TH-2024-222, DESY 24-207, P3H-24-104, TTP24-048",
    doi = "10.1016/j.physletb.2025.139532",
    journal = "Phys. Lett. B",
    volume = "866",
    pages = "139532",
    year = "2025"
}

@article{Sjostrand:2026rcz,
    author = {Sj{\"o}strand, Torbj{\"o}rn and Khoze, Valery A. and Preuss, Christian T.},
    title = "{Top pair threshold revisited}",
    eprint = "2605.19546",
    archivePrefix = "arXiv",
    primaryClass = "hep-ph",
    reportNumber = "MCNET-26-12, TTK-26-16, P3H-26-039",
    doi = "10.1140/epjc/s10052-026-16444-y",
    journal = "Eur. Phys. J. C",
    volume = "86",
    number = "10",
    pages = "1145",
    year = "2026"
}

@article{Bierlich:2018xfw,
    author = {Bierlich, Christian and Gustafson, G{\"o}sta and L{\"o}nnblad, Leif and Shah, Harsh},
    title = "{The Angantyr model for Heavy-Ion Collisions in PYTHIA8}",
    eprint = "1806.10820",
    archivePrefix = "arXiv",
    primaryClass = "hep-ph",
    reportNumber = "LU-TP-18-19, LU-TP 18-19, MCnet-18-12",
    doi = "10.1007/JHEP10(2018)134",
    journal = "JHEP",
    volume = "10",
    pages = "134",
    year = "2018"
}

@article{Sjostrand:2021dal,
    author = {Sj{\"o}strand, Torbj{\"o}rn and Utheim, Marius},
    title = "{Hadron interactions for arbitrary energies and species, with applications to cosmic rays}",
    eprint = "2108.03481",
    archivePrefix = "arXiv",
    primaryClass = "hep-ph",
    reportNumber = "LU TP 21-32, MCnet-21-14",
    doi = "10.1140/epjc/s10052-021-09953-5",
    journal = "Eur. Phys. J. C",
    volume = "82",
    number = "1",
    pages = "21",
    year = "2022"
}

@article{Lonnblad:2025ivw,
    author = {L{\"o}nnblad, Leif and Sj{\"o}strand, Torbj{\"o}rn},
    title = "{Cosmic ray simulation with PYTHIA}",
    eprint = "2512.13326",
    archivePrefix = "arXiv",
    primaryClass = "hep-ph",
    reportNumber = "MCNET-25-29",
    doi = "10.1140/epjc/s10052-026-15353-4",
    journal = "Eur. Phys. J. C",
    volume = "86",
    number = "2",
    pages = "108",
    year = "2026"
}

@article{Alameddine:2026cdo,
    author = "Alameddine, Jean-Marco and others",
    title = "{CORSIKA 8: A general framework for particle cascade simulations}",
    eprint = "2604.01850",
    archivePrefix = "arXiv",
    primaryClass = "astro-ph.IM",
    doi = "10.1016/j.astropartphys.2026.103265",
    journal = "Astropart. Phys.",
    volume = "182",
    pages = "103265",
    year = "2026"
}

@article{Rasmussen:2018dgo,
    author = {Rasmussen, Christine O. and Sj{\"o}strand, Torbj{\"o}rn},
    title = "{Models for total, elastic and diffractive cross sections}",
    eprint = "1804.10373",
    archivePrefix = "arXiv",
    primaryClass = "hep-ph",
    reportNumber = "LU TP 18-06, MCNET-18-08, LU-TP-18-06",
    doi = "10.1140/epjc/s10052-018-5940-8",
    journal = "Eur. Phys. J. C",
    volume = "78",
    number = "6",
    pages = "461",
    year = "2018"
}

@article{Mrenna:2016sih,
    author = "Mrenna, S. and Skands, P.",
    title = "{Automated Parton-Shower Variations in Pythia 8}",
    eprint = "1605.08352",
    archivePrefix = "arXiv",
    primaryClass = "hep-ph",
    reportNumber = "COEPP-MN-16-13, MCNET-16-14, FERMILAB-PUB-16-186-CD, MCNET-16-15",
    doi = "10.1103/PhysRevD.94.074005",
    journal = "Phys. Rev. D",
    volume = "94",
    number = "7",
    pages = "074005",
    year = "2016"
}

@article{Bierlich:2023fmh,
    author = "Bierlich, Christian and Ilten, Philip and Menzo, Tony and Mrenna, Stephen and Szewc, Manuel and Wilkinson, Michael K. and Youssef, Ahmed and Zupan, Jure",
    title = "{Reweighting Monte Carlo predictions and automated fragmentation variations in Pythia 8}",
    eprint = "2308.13459",
    archivePrefix = "arXiv",
    primaryClass = "hep-ph",
    reportNumber = "FERMILAB-PUB-23-414-CSAID",
    doi = "10.21468/SciPostPhys.16.5.134",
    journal = "SciPost Phys.",
    volume = "16",
    number = "5",
    pages = "134",
    year = "2024"
}

@article{Assi:2025gog,
    author = "Assi, Beno{\^\i}t and Bierlich, Christian and Ilten, Philip and Menzo, Tony and Mrenna, Stephen and Szewc, Manuel and Wilkinson, Michael K. and Youssef, Ahmed and Zupan, Jure",
    collaboration = "MLhad",
    title = "{Post-hoc reweighting of hadron production in the Lund string model}",
    eprint = "2505.00142",
    archivePrefix = "arXiv",
    primaryClass = "hep-ph",
    reportNumber = "FERMILAB-PUB-25-0267-CSAID, MCNET-25-07",
    doi = "10.21468/SciPostPhys.19.4.104",
    journal = "SciPost Phys.",
    volume = "19",
    number = "4",
    pages = "104",
    year = "2025"
}

@article{Bierlich:2026syi,
    author = {Bierlich, Christian and L{\"o}nnblad, Leif and Sj{\"o}strand, Torbj{\"o}rn},
    title = "{The Pythia facility}",
    eprint = "2603.01744",
    archivePrefix = "arXiv",
    primaryClass = "hep-ph",
    doi = "10.1007/s10751-026-02688-3",
    journal = "Hyperfine Interact.",
    volume = "247",
    number = "1",
    pages = "347",
    year = "2026"
}

@article{Assi:2026xih,
    author = "Assi, Benoit and Bierlich, Christan and Gambhir, Rikab and Ilten, Philip and Menzo, Tony and Mrenna, Stephen and Szewc, Manuel and Wilkinson, Michael K. and Youssef, Ahmed and Zupan, Jure",
    title = "{Vistas: A Visualization Interface for Particle Collision Simulations}",
    eprint = "2606.19524",
    archivePrefix = "arXiv",
    primaryClass = "physics.ed-ph",
    reportNumber = "FERMILAB-PUB-26-0384-CSAID, MCNET-26-15",
    month = "6",
    year = "2026"
}

@article{Assi:2026vsh,
    author = "Assi, Benoit and Bierlich, Christian and Gambhir, Rikab and Ilten, Philip and Menzo, Tony and Mrenna, Stephen and Szewc, Manuel and Wilkinson, Michael K. and Zupan, Jure",
    title = "{Pythia-Contrib: a modular contribution framework for the Pythia 8 event generator}",
    eprint = "2610.19111",
    archivePrefix = "arXiv",
    primaryClass = "hep-ph",
    reportNumber = "FERMILAB-PUB-26-0739-CSAID, MCNET-26-30",
    month = "10",
    year = "2026"
}

@article{Cacciari:2011ma,
    author = "Cacciari, Matteo and Salam, Gavin P. and Soyez, Gregory",
    title = "{FastJet User Manual}",
    eprint = "1111.6097",
    archivePrefix = "arXiv",
    primaryClass = "hep-ph",
    reportNumber = "CERN-PH-TH-2011-297",
    doi = "10.1140/epjc/s10052-012-1896-2",
    journal = "Eur. Phys. J. C",
    volume = "72",
    pages = "1896",
    year = "2012"
}

@article{Preuss:2024vyu,
    author = "Preuss, Christian T.",
    title = "{A partitioned dipole-antenna shower with improved transverse recoil}",
    eprint = "2403.19452",
    archivePrefix = "arXiv",
    primaryClass = "hep-ph",
    doi = "10.1007/JHEP07(2024)161",
    journal = "JHEP",
    volume = "07",
    pages = "161",
    year = "2024"
}

@article{Brooks:2020upa,
    author = "Brooks, Helen and Preuss, Christian T. and Skands, Peter",
    title = "{Sector Showers for Hadron Collisions}",
    eprint = "2003.00702",
    archivePrefix = "arXiv",
    primaryClass = "hep-ph",
    reportNumber = "CoEPP-MN-20-2, MCNET-20-09",
    doi = "10.1007/JHEP07(2020)032",
    journal = "JHEP",
    volume = "07",
    pages = "032",
    year = "2020"
}

@article{Hoche:2015sya,
    author = {H{\"o}che, Stefan and Prestel, Stefan},
    title = "{The midpoint between dipole and parton showers}",
    eprint = "1506.05057",
    archivePrefix = "arXiv",
    primaryClass = "hep-ph",
    reportNumber = "SLAC-PUB-16304, MCNET-15-13",
    doi = "10.1140/epjc/s10052-015-3684-2",
    journal = "Eur. Phys. J. C",
    volume = "75",
    number = "9",
    pages = "461",
    year = "2015"
}

@article{Kerbizi:2021pzn,
    author = {Kerbizi, Albi and L{\"o}nnblad, Leif},
    title = "{StringSpinner - adding spin to the PYTHIA string fragmentation}",
    eprint = "2105.09730",
    archivePrefix = "arXiv",
    primaryClass = "hep-ph",
    doi = "10.1016/j.cpc.2021.108234",
    journal = "Comput. Phys. Commun.",
    volume = "272",
    pages = "108234",
    year = "2022"
}

@article{Kerbizi:2023cde,
    author = {Kerbizi, Albi and L{\"o}nnblad, Leif},
    title = "{Extending StringSpinner to handle vector-meson spin}",
    eprint = "2305.05058",
    archivePrefix = "arXiv",
    primaryClass = "hep-ph",
    doi = "10.1016/j.cpc.2023.108886",
    journal = "Comput. Phys. Commun.",
    volume = "292",
    pages = "108886",
    year = "2023"
}

@article{Sjostrand:2002ip,
    author = "Sjöstrand, T. and Skands, Peter Z.",
    title = "{Baryon number violation and string topologies}",
    eprint = "hep-ph/0212264",
    archivePrefix = "arXiv",
    reportNumber = "LU-TP-02-46",
    doi = "10.1016/S0550-3213(03)00193-7",
    journal = "Nucl. Phys. B",
    volume = "659",
    pages = "243",
    year = "2003"
}

@article{Bierlich:2023okq,
    author = {Bierlich, Christian and Gustafson, G{\"o}sta and L{\"o}nnblad, Leif and Shah, Harsh},
    title = "{The dynamic hadronization of charm quarks in heavy-ion collisions}",
    eprint = "2309.12452",
    archivePrefix = "arXiv",
    primaryClass = "hep-ph",
    reportNumber = "LU-TP 23-13, MCNET-23-10",
    doi = "10.1140/epjc/s10052-024-12593-0",
    journal = "Eur. Phys. J. C",
    volume = "84",
    number = "3",
    pages = "231",
    year = "2024"
}

@article{Altmann:2024odn,
    author = "Altmann, Javira and Skands, Peter",
    title = "{String junctions revisited}",
    eprint = "2404.12040",
    archivePrefix = "arXiv",
    primaryClass = "hep-ph",
    doi = "10.1007/JHEP07(2024)238",
    journal = "JHEP",
    volume = "07",
    pages = "238",
    year = "2024"
}

@article{Bierlich:2022ned,
    author = {Bierlich, Christian and Chakraborty, Smita and Gustafson, G{\"o}sta and L{\"o}nnblad, Leif},
    title = "{Strangeness enhancement across collision systems without a plasma}",
    eprint = "2205.11170",
    archivePrefix = "arXiv",
    primaryClass = "hep-ph",
    reportNumber = "LU-TP-22-25, MCnet-22-11",
    doi = "10.1016/j.physletb.2022.137571",
    journal = "Phys. Lett. B",
    volume = "835",
    pages = "137571",
    year = "2022"
}

@article{Altmann:2025afh,
    author = "Altmann, Javira and Bernardinis, Lorenzo and Skands, Peter and Zaccolo, Valentina",
    title = "{Closepacking effects on strangeness and baryon production at the LHC}",
    eprint = "2512.00671",
    archivePrefix = "arXiv",
    primaryClass = "hep-ph",
    doi = "10.1007/JHEP04(2026)164",
    journal = "JHEP",
    volume = "04",
    pages = "164",
    year = "2026"
}

@article{Bierlich:2026zls,
    author = "Bierlich, Christian",
    title = "{Colours and Flavours: ropes and colour reconnection as string multiplets}",
    eprint = "2611.20705",
    archivePrefix = "arXiv",
    primaryClass = "hep-ph",
    doi = "10.1146/annurev-nucl-092625-065346",
    month = "11",
    year = "2026"
}

@article{Bierlich:2026kud,
    author = "Bierlich, Christian",
    title = "{Lossy Lorentz boosts at ultra-relativistic energies: Numerical study and source survey of high-energy physics software}",
    eprint = "2610.21897",
    archivePrefix = "arXiv",
    primaryClass = "hep-ph",
    reportNumber = "MCNET-26-31",
    month = "10",
    year = "2026"
}

@article{Alwall:2011uj,
    author = "Alwall, Johan and Herquet, Michel and Maltoni, Fabio and Mattelaer, Olivier and Stelzer, Tim",
    title = "{MadGraph 5 : Going Beyond}",
    eprint = "1106.0522",
    archivePrefix = "arXiv",
    primaryClass = "hep-ph",
    reportNumber = "FERMILAB-PUB-11-448-T",
    doi = "10.1007/JHEP06(2011)128",
    journal = "JHEP",
    volume = "06",
    pages = "128",
    year = "2011"
}

@article{Alwall:2014hca,
    author = "Alwall, J. and Frederix, R. and Frixione, S. and Hirschi, V. and Maltoni, F. and Mattelaer, O. and Shao, H. -S. and Stelzer, T. and Torrielli, P. and Zaro, M.",
    title = "{The automated computation of tree-level and next-to-leading order differential cross sections, and their matching to parton shower simulations}",
    eprint = "1405.0301",
    archivePrefix = "arXiv",
    primaryClass = "hep-ph",
    reportNumber = "CERN-PH-TH-2014-064, CP3-14-18, LPN14-066, MCNET-14-09, ZU-TH-14-14",
    doi = "10.1007/JHEP07(2014)079",
    journal = "JHEP",
    volume = "07",
    pages = "079",
    year = "2014"
}

@techreport{ATLAS:2020pnm,
    author = "{ATLAS Collaboration}",
    title = "{ATLAS HL-LHC Computing Conceptual Design Report}",
    institution = "CERN",
    address = "Geneva",
    number = "CERN-LHCC-2020-015, LHCC-G-178",
    year = "2020"
}

@techreport{CMS-DP-2026-004,
    author = "{CMS Collaboration}",
    title = "{CMS Resource Projection Study for HL-LHC}",
    institution = "CERN",
    address = "Geneva",
    number = "CMS-DP-2026-004",
    note = "\url{https://cds.cern.ch/record/2953830}",
    year = "2026"
}

@techreport{CERN-LHCC-2022-005,
    author = "{ATLAS Collaboration}",
    title = "{ATLAS Software and Computing HL-LHC Roadmap}",
    institution = "CERN",
    address = "Geneva",
    number = "CERN-LHCC-2022-005, LHCC-G-182",
    note = "\url{https://cds.cern.ch/record/2802918}",
    year = "2022"
}

@article{Hagebock:2025jyk,
    author = {Hageb{\"o}ck, Stephan and Massaro, Daniele and Mattelaer, Olivier and Roiser, Stefan and Valassi, Andrea and Wettersten, Zenny},
    title = "{Data-parallel leading-order event generation in MadGraph5{\_}aMC@NLO}",
    eprint = "2507.21039",
    archivePrefix = "arXiv",
    primaryClass = "hep-ph",
    month = "7",
    year = "2025"
}

@article{Valassi:2025gmq,
    author = "Valassi, Andrea",
    title = "{New GPU developments in the Madgraph CUDACPP plugin: kernel splitting, helicity streams, cuBLAS color sums}",
    eprint = "2510.05392",
    archivePrefix = "arXiv",
    primaryClass = "physics.comp-ph",
    month = "10",
    year = "2025"
}

@article{Heimel:2026hgp,
    author = "Heimel, Theo and Mattelaer, Olivier and Winterhalder, Ramon",
    title = "{MadSpace -- Event Generation for the Era of GPUs and ML}",
    eprint = "2602.06895",
    archivePrefix = "arXiv",
    primaryClass = "hep-ph",
    reportNumber = "MCNET-26-01, IRMP-CP3-26-04, TIF-UNIMI-2026-1",
    month = "2",
    year = "2026"
}

@article{Maltoni:2002qb,
    author = "Maltoni, Fabio and Stelzer, Tim",
    title = "{MadEvent: Automatic event generation with MadGraph}",
    eprint = "hep-ph/0208156",
    archivePrefix = "arXiv",
    doi = "10.1088/1126-6708/2003/02/027",
    journal = "JHEP",
    volume = "02",
    pages = "027",
    year = "2003"
}

@article{Heimel:2022wyj,
    author = "Heimel, Theo and Winterhalder, Ramon and Butter, Anja and Isaacson, Joshua and Krause, Claudius and Maltoni, Fabio and Mattelaer, Olivier and Plehn, Tilman",
    title = "{MadNIS - Neural multi-channel importance sampling}",
    eprint = "2212.06172",
    archivePrefix = "arXiv",
    primaryClass = "hep-ph",
    reportNumber = "IRMP-CP3-22-56, MCNET-22-22, FERMILAB-PUB-22-915-T",
    doi = "10.21468/SciPostPhys.15.4.141",
    journal = "SciPost Phys.",
    volume = "15",
    number = "4",
    pages = "141",
    year = "2023"
}

@article{Heimel:2023ngj,
    author = "Heimel, Theo and Huetsch, Nathan and Maltoni, Fabio and Mattelaer, Olivier and Plehn, Tilman and Winterhalder, Ramon",
    title = "{The MadNIS reloaded}",
    eprint = "2311.01548",
    archivePrefix = "arXiv",
    primaryClass = "hep-ph",
    reportNumber = "IRMP-CP3-23-56, MCNET-23-12",
    doi = "10.21468/SciPostPhys.17.1.023",
    journal = "SciPost Phys.",
    volume = "17",
    number = "1",
    pages = "023",
    year = "2024"
}

@article{Heimel:2024wph,
    author = "Heimel, Theo and Mattelaer, Olivier and Plehn, Tilman and Winterhalder, Ramon",
    title = "{Differentiable MadNIS-Lite}",
    eprint = "2408.01486",
    archivePrefix = "arXiv",
    primaryClass = "hep-ph",
    reportNumber = "IRMP-CP3-24-23",
    doi = "10.21468/SciPostPhys.18.1.017",
    journal = "SciPost Phys.",
    volume = "18",
    number = "1",
    pages = "017",
    year = "2025"
}

@article{Heimel:2026uiv,
    author = "Heimel, Theo and Mattelaer, Olivier and Massaro, Daniele and Winterhalder, Ramon",
    title = "{MadNIS, Ready for Production at LO}",
    eprint = "2610.17177",
    archivePrefix = "arXiv",
    primaryClass = "hep-ph",
    reportNumber = "IRMP-CP3-26-32, MCNET-26-30, TIF-UNIMI-2026-15",
    month = "10",
    year = "2026"
}

@article{Frederix:2024uvy,
    author = "Frederix, Rikkert and Vitos, Timea",
    title = "{Leading-colour-based unweighted event generation for multi-parton tree-level processes}",
    eprint = "2409.12128",
    archivePrefix = "arXiv",
    primaryClass = "hep-ph",
    doi = "10.1007/JHEP12(2024)201",
    journal = "JHEP",
    volume = "12",
    pages = "201",
    year = "2024"
}

@article{Frederix:2026ejl,
    author = "Frederix, Rikkert and Vitos, Timea",
    title = "{Event generation with exponential scaling in multiplicity using AmpliCol}",
    eprint = "2601.19483",
    archivePrefix = "arXiv",
    primaryClass = "hep-ph",
    doi = "10.1007/JHEP04(2026)192",
    journal = "JHEP",
    volume = "04",
    pages = "192",
    year = "2026"
}

@article{Artoisenet:2012st,
    author = "Artoisenet, Pierre and Frederix, Rikkert and Mattelaer, Olivier and Rietkerk, Robbert",
    title = "{Automatic spin-entangled decays of heavy resonances in Monte Carlo simulations}",
    eprint = "1212.3460",
    archivePrefix = "arXiv",
    primaryClass = "hep-ph",
    reportNumber = "NIKHEF-2012-021, CERN-PH-TH-2012-329",
    doi = "10.1007/JHEP03(2013)015",
    journal = "JHEP",
    volume = "03",
    pages = "015",
    year = "2013"
}

@article{Frixione:2007zp,
    author = "Frixione, Stefano and Laenen, Eric and Motylinski, Patrick and Webber, Bryan R.",
    title = "{Angular correlations of lepton pairs from vector boson and top quark decays in Monte Carlo simulations}",
    eprint = "hep-ph/0702198",
    archivePrefix = "arXiv",
    reportNumber = "CAVENDISH-HEP-07-01, GEF-TH-09-2007, ITP-UU-07-10, NIKHEF-2007-004",
    doi = "10.1088/1126-6708/2007/04/081",
    journal = "JHEP",
    volume = "04",
    pages = "081",
    year = "2007"
}

@article{Argyropoulos:2026qnd,
    author = "Argyropoulos, Spyros and Durupt, Valentin and Mattelaer, Olivier",
    title = "{MadSpin2: automated spin-entangled decays of heavy resonances via the spin-density matrix formalism}",
    eprint = "2609.02794",
    archivePrefix = "arXiv",
    primaryClass = "hep-ph",
    reportNumber = "IRMP-CP3-26-28, COMETA-2026-33, MLQC4FC-2026-0003",
    month = "9",
    year = "2026"
}

@article{Berends:1987me,
    author = "Berends, Frits A. and Giele, W. T.",
    title = "{Recursive Calculations for Processes with n Gluons}",
    reportNumber = "Print-88-0100 (LEIDEN)",
    doi = "10.1016/0550-3213(88)90442-7",
    journal = "Nucl. Phys. B",
    volume = "306",
    pages = "759--808",
    year = "1988"
}

@article{Frederix:2026dyl,
    author = {Frederix, Rikkert and Roiser, Stefan and Sch{\"o}fbeck, Robert and Wettersten, Zenny and Zaro, Marco},
    title = "{A multi-event interface for next-to-leading order calculations in MadGraph5{\_}aMC@NLO}",
    eprint = "2602.09111",
    archivePrefix = "arXiv",
    primaryClass = "hep-ph",
    reportNumber = "TIF-UNIMI-2026-3",
    month = "2",
    year = "2026"
}

@article{Valassi:2026pgd,
    author = "Valassi, Andrea",
    title = "{MadVfold: accelerating NLO event generation and reducing negative weights with SIMD vectorization and GPUs}",
    eprint = "2609.23500",
    archivePrefix = "arXiv",
    primaryClass = "physics.comp-ph",
    month = "9",
    year = "2026"
}

@article{DeCrescenzo:2026tsp,
    author = "De Crescenzo, Giovanni and Villadamigo, Javier Mari{\~n}o and Elmer, Nina and Heimel, Theo and Plehn, Tilman and Winterhalder, Ramon and Zaro, Marco",
    title = "{MadNIS at NLO}",
    eprint = "2603.22407",
    archivePrefix = "arXiv",
    primaryClass = "hep-ph",
    reportNumber = "TIF-UNIMI-2026-2, IRMP-CP3-26-06, MCNET-26-04",
    month = "3",
    year = "2026"
}

@article{Chen:2022gxv,
    author = "Chen, Junmou and Hagiwara, Kaoru and Kanzaki, Junichi and Mawatari, Kentarou",
    title = "{Helicity amplitudes without gauge cancellation for electroweak processes}",
    eprint = "2203.10440",
    archivePrefix = "arXiv",
    primaryClass = "hep-ph",
    reportNumber = "KEK-TH-2403, IPMU22-0008",
    doi = "10.1140/epjc/s10052-023-12093-7",
    journal = "Eur. Phys. J. C",
    volume = "83",
    number = "10",
    pages = "922",
    year = "2023",
    note = "[Erratum: Eur.Phys.J.C 84, 97 (2024)]"
}

@article{Chen:2022xlg,
    author = "Chen, Junmou and Hagiwara, Kaoru and Kanzaki, Junichi and Mawatari, Kentarou and Zheng, Ya-Juan",
    title = "{Helicity amplitudes in light-cone and Feynman-diagram gauges}",
    eprint = "2211.14562",
    archivePrefix = "arXiv",
    primaryClass = "hep-ph",
    reportNumber = "KEK-TH-2471, IPMU22-0055",
    doi = "10.1140/epjp/s13360-024-05067-5",
    journal = "Eur. Phys. J. Plus",
    volume = "139",
    number = "4",
    pages = "332",
    year = "2024"
}

@article{Hagiwara:2024xdh,
    author = "Hagiwara, Kaoru and Kanzaki, Junichi and Mattelaer, Olivier and Mawatari, Kentarou and Zheng, Ya-Juan",
    title = "{Automatic generation of helicity amplitudes in the Feynman-diagram gauge}",
    eprint = "2405.01256",
    archivePrefix = "arXiv",
    primaryClass = "hep-ph",
    reportNumber = "KEK-TH-2616, IRMP-CP3-24-12",
    doi = "10.1103/PhysRevD.110.056024",
    journal = "Phys. Rev. D",
    volume = "110",
    number = "5",
    pages = "056024",
    year = "2024"
}

@article{Bewick:2023tfi,
    author = "Bewick, Gavin and others",
    title = "{Herwig 7.3 release note}",
    eprint = "2312.05175",
    archivePrefix = "arXiv",
    primaryClass = "hep-ph",
    reportNumber = "CERN-TH-2023-223, HERWIG-2023-01, KA-TP-28-2023, MCnet-23-19, IPPP/23/66",
    doi = "10.1140/epjc/s10052-024-13211-9",
    journal = "Eur. Phys. J. C",
    volume = "84",
    number = "10",
    pages = "1053",
    year = "2024"
}

@article{Bellm:2019zci,
	author = "Bellm, Johannes and others",
	title = "{Herwig 7.2 release note}",
	eprint = "1912.06509",
	archivePrefix = "arXiv",
	primaryClass = "hep-ph",
	reportNumber = "MAN/HEP/2019/011, CERN-TH-2019-213, IFJPAN-IV-2019-18, HERWIG-2019-02, UWTHPH-19-36, KA-TP-24-2019, LU-TP 19-57, MCnet-19-28, IPPP/19/91",
	doi = "10.1140/epjc/s10052-020-8011-x",
	journal = "Eur. Phys. J. C",
	volume = "80",
	number = "5",
	pages = "452",
	year = "2020"
}

@article{Bellm:2017bvx,
	author = "Bellm, Johannes and others",
	title = "{Herwig 7.1 Release Note}",
	eprint = "1705.06919",
	archivePrefix = "arXiv",
	primaryClass = "hep-ph",
	reportNumber = "CERN-PH-TH-2017-109, CERN-TH-2017-109, MAN-HEP-2017-08, UWTHPH-2017-10, IFJPAN-IV-2017-7, NIKHEF-2017-026, HERWIG-2017-02, KA-TP-19-2017, MCNET-17-08, IPPP-17-40",
	month = "5",
	year = "2017"
}

@article{Bellm:2025pcw,
    author = "Bellm, J. and others",
    title = "{The Physics of Herwig 7}",
    eprint = "2512.16645",
    archivePrefix = "arXiv",
    primaryClass = "hep-ph",
    reportNumber = "CERN-TH-2025-252, IPPP-25-57, HERWIG-2025-01, KA-TP-36-2025, MCNET-25-31",
}

@article{Sherpa:2024mfk,
    author = "Bothmann, Enrico and others",
    collaboration = "Sherpa",
    title = "{Event generation with Sherpa 3}",
    eprint = "2410.22148",
    archivePrefix = "arXiv",
    primaryClass = "hep-ph",
    reportNumber = "IPPP/24/67, LTH-1385, FERMILAB-PUB-24-0748-T, ZU-TH 51/24, MCNET-24-17, CERN-TH-2024-171",
    doi = "10.1007/JHEP12(2024)156",
    journal = "JHEP",
    volume = "12",
    pages = "156",
    year = "2024"
}

@article{Krauss:2026dnq,
    author = "Krauss, Frank and Meinzinger, Peter",
    title = "{Automated higher-order predictions for ultra-peripheral collisions with full impact-parameter dependence}",
    eprint = "2607.18834",
    archivePrefix = "arXiv",
    primaryClass = "hep-ph",
    reportNumber = "ZU-TH 26/26, IPPP/26/57",
    month = "7",
    year = "2026"
}

@article{ATLAS:2026wrz,
    author = "Aad, Georges and others",
    collaboration = "ATLAS",
    title = "{Differential measurements of $\gamma\gamma\to\tau\tau$ and constraints on $\tau$-lepton electromagnetic moments in Pb+Pb collisions at $\sqrt{s_{\mathrm{NN}}}=5.02$~TeV with ATLAS}",
    eprint = "2605.04584",
    archivePrefix = "arXiv",
    primaryClass = "nucl-ex",
    reportNumber = "CERN-EP-2026-135",
    doi = "10.1007/JHEP10(2026)053",
    journal = "JHEP",
    volume = "10",
    pages = "053",
    year = "2026"
}

@article{ATLAS:2024mvt,
    author = "Aad, Georges and others",
    collaboration = "ATLAS",
    title = "{Measurement of photonuclear jet production in ultraperipheral Pb+Pb collisions at $\sqrt{s_{\mathrm{NN}}}=5.02$~TeV with the ATLAS detector}",
    eprint = "2409.11060",
    archivePrefix = "arXiv",
    primaryClass = "nucl-ex",
    reportNumber = "CERN-EP-2024-221",
    doi = "10.1103/PhysRevD.111.052006",
    journal = "Phys. Rev. D",
    volume = "111",
    number = "5",
    pages = "052006",
    year = "2025"
}

@inproceedings{Chithirasreemadam:2026xqy,
    author = "Chithirasreemadam, Madhav and Guzey, Vadim and Hekhorn, Felix and Helenius, Ilkka and Paukkunen, Hannu",
    title = "{New parton distribution functions of the real photon}",
    booktitle = "{33rd International Workshop on Deep Inelastic Scattering and Related Subjects}",
    eprint = "2609.17163",
    archivePrefix = "arXiv",
    primaryClass = "hep-ph",
    month = "9",
    year = "2026"
}

@article{AbdulKhalek:2022fyi,
    author = "Abdul Khalek, Rabah and Gauld, Rhorry and Giani, Tommaso and Nocera, Emanuele R. and Rabemananjara, Tanjona R. and Rojo, Juan",
    title = "{nNNPDF3.0: evidence for a modified partonic structure in heavy nuclei}",
    eprint = "2201.12363",
    archivePrefix = "arXiv",
    primaryClass = "hep-ph",
    reportNumber = "Nikhef-2021-028, BONN-TH-2021-14",
    doi = "10.1140/epjc/s10052-022-10417-7",
    journal = "Eur. Phys. J. C",
    volume = "82",
    number = "6",
    pages = "507",
    year = "2022"
}

@article{Herren:2022jej,
    author = {Herren, Florian and H{\"o}che, Stefan and Krauss, Frank and Reichelt, Daniel and Schönherr, Marek},
    title = "{A new approach to color-coherent parton evolution}",
    eprint = "2208.06057",
    archivePrefix = "arXiv",
    primaryClass = "hep-ph",
    reportNumber = "FERMILAB-PUB-22-556-T, IPPP/22/58, MCNET-22-14",
    doi = "10.1007/JHEP10(2023)091",
    journal = "JHEP",
    volume = "10",
    pages = "091",
    year = "2023"
}

@article{Hoche:2026dup,
    author = {H{\"o}che, Stefan and Reichelt, Daniel},
    title = "{Resonance- and width-aware parton shower evolution and NLO matching}",
    eprint = "2604.13978",
    archivePrefix = "arXiv",
    primaryClass = "hep-ph",
    reportNumber = "FERMILAB-PUB-26-0230-T, CERN-TH-2026-085, MCNET-26-06",
    doi = "10.1007/JHEP09(2026)176",
    journal = "JHEP",
    volume = "09",
    pages = "176",
    year = "2026"
}

@article{Orr:1994ar,
    author = "Orr, Lynne H. and Stirling, W. James",
    title = "{Additional soft jets in $t\bar{t}$ production at the Tevatron $p\bar{p}$ collider}",
    eprint = "hep-ph/9409238",
    archivePrefix = "arXiv",
    reportNumber = "DTP-94-60, UR-1365, ER-40685-815",
    doi = "10.1103/PhysRevD.51.1077",
    journal = "Phys. Rev. D",
    volume = "51",
    pages = "1077--1085",
    year = "1995"
}

@article{Flower:2026lui,
    author = {Flower, Lois and Roper, Joanne and Sch{\"o}nherr, Marek},
    title = "{A resonance-aware MC@NLO QCD+EW-matched calculation of lepton-pair production}",
    eprint = "2607.06059",
    archivePrefix = "arXiv",
    primaryClass = "hep-ph",
    reportNumber = "IPPP/26/55, MCnet-26-21",
    month = "7",
    year = "2026"
}

@article{Assi:2025ibi,
    author = {Assi, Beno{\^\i}t and H{\"o}che, Stefan and Lee, Kyle and Thaler, Jesse},
    title = "{QCD Theory Meets Information Theory}",
    eprint = "2501.17219",
    archivePrefix = "arXiv",
    primaryClass = "hep-ph",
    reportNumber = "FERMILAB-PUB-25-0029-T, MIT-CTP 5827, MCNET-25-01",
    doi = "10.1103/gf42-qzd9",
    journal = "Phys. Rev. Lett.",
    volume = "135",
    number = "13",
    pages = "131901",
    year = "2025"
}

@article{Jaynes:1957zza,
    author = "Jaynes, E. T.",
    title = "{Information Theory and Statistical Mechanics}",
    doi = "10.1103/PhysRev.106.620",
    journal = "Phys. Rev.",
    volume = "106",
    pages = "620--630",
    year = "1957"
}

@article{Jaynes:1957zz,
    author = "Jaynes, E. T.",
    title = "{Information Theory and Statistical Mechanics. II}",
    doi = "10.1103/PhysRev.108.171",
    journal = "Phys. Rev.",
    volume = "108",
    pages = "171--190",
    year = "1957"
}

@article{Assi:2026tfh,
    author = "Assi, Beno{\^\i}t and Lee, Kyle and Thaler, Jesse",
    title = "{Improving parton shower predictions via precision moments of energy flow polynomials}",
    eprint = "2604.00084",
    archivePrefix = "arXiv",
    primaryClass = "hep-ph",
    reportNumber = "MIT-CTP/6020",
    doi = "10.1007/JHEP09(2026)191",
    journal = "JHEP",
    volume = "09",
    pages = "191",
    year = "2026"
}

@article{Assi:2026tqz,
    author = {Assi, Beno{\^\i}t and Bothmann, Enrico and Campbell, John and G{\"u}tschow, Christian and H{\"o}che, Stefan and Ju, Wan-Li and Knobbe, Max and Sch{\"o}nherr, Marek and Thaler, Jesse and Wagman, Michael L.},
    title = "{Drell--Yan lepton pair production from low to high transverse momentum}",
    eprint = "2610.02169",
    archivePrefix = "arXiv",
    primaryClass = "hep-ph",
    reportNumber = "FERMILAB-PUB-26-0706-T, IPPP/26/68, MIT-CTP 6120, MCNET-26-28",
    month = "10",
    year = "2026"
}

@article{Neumann:2022lft,
    author = "Neumann, Tobias and Campbell, John",
    title = "{Fiducial Drell--Yan production at the LHC improved by transverse-momentum resummation at N$^4$LL$'$+N$^3$LO}",
    eprint = "2207.07056",
    archivePrefix = "arXiv",
    primaryClass = "hep-ph",
    reportNumber = "FERMILAB-PUB-22-528-T",
    doi = "10.1103/PhysRevD.107.L011506",
    journal = "Phys. Rev. D",
    volume = "107",
    number = "1",
    pages = "L011506",
    year = "2023"
}

@article{Ju:2021lah,
    author = {Ju, Wan-Li and Sch{\"o}nherr, Marek},
    title = "{The $q_T$ and $\Delta\phi$ spectra in $W$ and $Z$ production at the LHC at N$^3$LL$'$+N$^2$LO}",
    eprint = "2106.11260",
    archivePrefix = "arXiv",
    primaryClass = "hep-ph",
    reportNumber = "IPPP/20/117, MCnet-21-12",
    doi = "10.1007/JHEP10(2021)088",
    journal = "JHEP",
    volume = "10",
    pages = "088",
    year = "2021"
}

@article{Avkhadiev:2023poz,
    author = "Avkhadiev, Artur and Shanahan, Phiala E. and Wagman, Michael L. and Zhao, Yong",
    title = "{Collins--Soper kernel from lattice QCD at the physical pion mass}",
    eprint = "2307.12359",
    archivePrefix = "arXiv",
    primaryClass = "hep-lat",
    reportNumber = "MIT-CTP/5587, FERMILAB-PUB-23-375-T",
    doi = "10.1103/PhysRevD.108.114505",
    journal = "Phys. Rev. D",
    volume = "108",
    number = "11",
    pages = "114505",
    year = "2023"
}

@article{Avkhadiev:2024mgd,
    author = "Avkhadiev, Artur and Shanahan, Phiala E. and Wagman, Michael L. and Zhao, Yong",
    title = "{Determination of the Collins--Soper Kernel from Lattice QCD}",
    eprint = "2402.06725",
    archivePrefix = "arXiv",
    primaryClass = "hep-lat",
    reportNumber = "FERMILAB-PUB-24-0037-T, MIT-CTP/5677",
    doi = "10.1103/PhysRevLett.132.231901",
    journal = "Phys. Rev. Lett.",
    volume = "132",
    number = "23",
    pages = "231901",
    year = "2024"
}

@article{Bothmann:2023gew,
    author = {Bothmann, Enrico and Childers, Taylor and Giele, Walter and H{\"o}che, Stefan and Isaacson, Joshua and Knobbe, Max},
    title = "{A portable parton-level event generator for the high-luminosity LHC}",
    eprint = "2311.06198",
    archivePrefix = "arXiv",
    primaryClass = "hep-ph",
    reportNumber = "FERMILAB-PUB-23-641-T, MCNET-23-18",
    doi = "10.21468/SciPostPhys.17.3.081",
    journal = "SciPost Phys.",
    volume = "17",
    number = "3",
    pages = "081",
    year = "2024"
}

@article{Iskauskas:2026rxi,
    author = "Iskauskas, Andrew and Knobbe, Max and Krauss, Frank and Schumann, Steffen",
    title = "{Robust calibration of non-perturbative models with history matching}",
    eprint = "2602.22324",
    archivePrefix = "arXiv",
    primaryClass = "hep-ph",
    reportNumber = "FERMILAB-PUB-26-0091-T, IPPP/26/018, MCNET-26-02",
    doi = "10.1007/JHEP08(2026)066",
    journal = "JHEP",
    volume = "08",
    pages = "066",
    year = "2026"
}

@article{Bothmann:2016nao,
    author = {Bothmann, Enrico and Sch{\"o}nherr, Marek and Schumann, Steffen},
    title = "{Reweighting QCD matrix-element and parton-shower calculations}",
    eprint = "1606.08753",
    archivePrefix = "arXiv",
    primaryClass = "hep-ph",
    reportNumber = "MCNET-16-22, ZU-TH-21-16, ZU--TH--21-16",
    doi = "10.1140/epjc/s10052-016-4430-0",
    journal = "Eur. Phys. J. C",
    volume = "76",
    number = "11",
    pages = "590",
    year = "2016"
}

@article{Pabst:2026pwv,
    author = "Pabst, Moritz and Knobbe, Max and Krauss, Frank and Schumann, Steffen",
    title = "{Reweighting underlying event and colour reconnection parameter variations in Sherpa}",
    eprint = "2606.24702",
    archivePrefix = "arXiv",
    primaryClass = "hep-ph",
    reportNumber = "FERMILAB-PUB-26-0425-T, IPPP/26/53, MCNET-26-16",
    doi = "10.1007/JHEP09(2026)087",
    journal = "JHEP",
    volume = "09",
    pages = "087",
    year = "2026"
}

@article{Carrivale:2025mjy,
    author = "Carrivale, Costanza and others",
    title = "{Precise standard-model predictions for polarised Z-boson pair production and decay at the LHC}",
    eprint = "2505.09686",
    archivePrefix = "arXiv",
    primaryClass = "hep-ph",
    reportNumber = "COMETA-2025-16, IFJPAN-IV-2025-10, IPPP/25/22, MCNET-25-07",
    doi = "10.1140/epjc/s10052-025-15069-x",
    journal = "Eur. Phys. J. C",
    volume = "85",
    number = "11",
    pages = "1342",
    year = "2025"
}

@article{Price:2025fiu,
    author = "Price, Alan and Krauss, Frank",
    title = "{Toward a fully automated differential NNLO$_{\mathrm{EW}}$ generator for lepton colliders}",
    eprint = "2512.04959",
    archivePrefix = "arXiv",
    primaryClass = "hep-ph",
    reportNumber = "IPPP/25/86, MCNET-25-28",
    doi = "10.1103/rt7d-7jf9",
    journal = "Phys. Rev. D",
    volume = "113",
    number = "7",
    pages = "073008",
    year = "2026"
}

@article{Price:2025pru,
    author = "Price, Alan",
    title = "{Precise predictions for $\mu^\pm e^-\to\mu^\pm e^-$ at the MUonE experiment}",
    eprint = "2512.14431",
    archivePrefix = "arXiv",
    primaryClass = "hep-ph",
    reportNumber = "MCNET-25-30",
    doi = "10.1007/JHEP03(2026)070",
    journal = "JHEP",
    volume = "03",
    pages = "070",
    year = "2026"
}

@article{Menzo:2025cim,
    author = {Menzo, Tony and Roman, Alexander and Gleyzer, Sergei and Matchev, Konstantin and Fleming, George T. and H{\"o}che, Stefan and Mrenna, Stephen and Shyamsundar, Prasanth},
    title = "{HEPTAPOD: Orchestrating High Energy Physics Workflows Towards Autonomous Agency}",
    eprint = "2512.15867",
    archivePrefix = "arXiv",
    primaryClass = "hep-ph",
    reportNumber = "FERMILAB-PUB-25-0923-CSAID-ETD-T",
    month = "12",
    year = "2025"
}

@article{Bellm:2015jjp,
    author = "Bellm, Johannes and others",
    title = "{Herwig 7.0/Herwig++ 3.0 release note}",
    eprint = "1512.01178",
    archivePrefix = "arXiv",
    primaryClass = "hep-ph",
    reportNumber = "CERN-PH-TH-2015-289, MAN-HEP-2015-15, IFJPAN-IV-2015-13, KA-TP-18-2015, DCPT-15-142, MCNET-15-28, IPPP-15-71, HERWIG-2015-01",
    doi = "10.1140/epjc/s10052-016-4018-8",
    journal = "Eur. Phys. J. C",
    volume = "76",
    number = "4",
    pages = "196",
    year = "2016"
}

@article{Platzer:2011bc,
	author = "Pl{\"a}tzer, Simon and Gieseke, Stefan",
	title = "{Dipole Showers and Automated NLO Matching in Herwig++}",
	eprint = "1109.6256",
	archivePrefix = "arXiv",
	primaryClass = "hep-ph",
	reportNumber = "DESY-11-162, KA-TP-24-2011, HERWIG-11-01, MCNET-11-24",
	doi = "10.1140/epjc/s10052-012-2187-7",
	journal = "Eur. Phys. J. C",
	volume = "72",
	pages = "2187",
	year = "2012"
}

@article{Sarmah:2024hdk,
    author = "Sarmah, Pratixan and Si{\'o}dmok, Andrzej and Whitehead, James",
    title = "{KrkNLO matching for colour-singlet processes}",
    eprint = "2409.16417",
    archivePrefix = "arXiv",
    primaryClass = "hep-ph",
    reportNumber = "MCnet-24-14",
    doi = "10.1007/JHEP01(2025)062",
    journal = "JHEP",
    volume = "01",
    pages = "062",
    year = "2025"
}

@article{Sarmah:2025vnb,
    author = "Sarmah, Pratixan and Si{\'o}dmok, Andrzej and Whitehead, James",
    title = "{KrkNLO matching and phenomenology for vector boson processes}",
    eprint = "2511.16605",
    archivePrefix = "arXiv",
    primaryClass = "hep-ph",
    reportNumber = "CERN-TH-2025-231/MCNET-25-26, CERN-TH-2025-231, MCNET-25-26",
    month = "11",
    year = "2025"
}

@article{Whitehead:2025ffi,
    author = "Whitehead, James",
    title = "{Monte Carlo efficiency via negative weight reduction}",
    doi = "10.1051/epjconf/202533701322",
    journal = "EPJ Web Conf.",
    volume = "337",
    pages = "01322",
    year = "2025"
}

@article{Delorme:2025teo,
    author = "Delorme, St{\'e}phane and Kusina, Aleksander and Si{\'o}dmok, Andrzej and Whitehead, James",
    title = "{Factorisation schemes for proton PDFs}",
    eprint = "2501.18289",
    archivePrefix = "arXiv",
    primaryClass = "hep-ph",
    reportNumber = "CERN-TH-2025-037, IFJPAN-IV-2025-3, MCNET-25-02",
    doi = "10.1140/epjc/s10052-025-14194-x",
    journal = "Eur. Phys. J. C",
    volume = "85",
    number = "5",
    pages = "505",
    year = "2025",
    note = "[Erratum: Eur.Phys.J.C 85, 1151 (2025)]"
}

@article{Delorme:2026vln,
    author = "Delorme, St{\'e}phane and Kusina, Aleksander and Si{\'o}dmok, Andrzej and Whitehead, James",
    title = "{PDF evolution in alternative factorisation schemes}",
    eprint = "2606.23813",
    archivePrefix = "arXiv",
    primaryClass = "hep-ph",
    reportNumber = "IFJPAN-IV-2026-14, MCNET-26-16",
    doi = "10.1140/epjc/s10052-026-16303-w",
    journal = "Eur. Phys. J. C",
    volume = "86",
    number = "9",
    pages = "1111",
    year = "2026"
}

@article{Masouminia:2026bhk,
    author = "Masouminia, M. R. and Papaefstathiou, A. and Richardson, P.",
    title = "{Polarized Deep-Inelastic Scattering with Spin Correlations in Herwig 7}",
    eprint = "2606.23845",
    archivePrefix = "arXiv",
    primaryClass = "hep-ph",
    reportNumber = "IPPP-26-47, MCnet-26-17",
    month = "6",
    year = "2026"
}

@article{Masouminia:2025kec,
    author = "Masouminia, M. R. and Richardson, P.",
    title = "{Quarkonium parton shower in Herwig 7}",
    eprint = "2508.06307",
    archivePrefix = "arXiv",
    primaryClass = "hep-ph",
    reportNumber = "IPPP/25/06",
    doi = "10.1007/JHEP06(2026)082",
    journal = "JHEP",
    volume = "06",
    pages = "082",
    year = "2026"
}

@article{Bewick:2019rbu,
    author = "Bewick, Gavin and Ferrario Ravasio, Silvia and Richardson, Peter and Seymour, Michael H.",
    title = "{Logarithmic accuracy of angular-ordered parton showers}",
    eprint = "1904.11866",
    archivePrefix = "arXiv",
    primaryClass = "hep-ph",
    reportNumber = "MAN/HEP/2019/003, CERN-TH-2019-047, MCnet-19-08, IPPP/19/30",
    doi = "10.1007/JHEP04(2020)019",
    journal = "JHEP",
    volume = "04",
    pages = "019",
    year = "2020"
}

@article{Bewick:2021nhc,
    author = "Bewick, Gavin and Ferrario Ravasio, Silvia and Richardson, Peter and Seymour, Michael H.",
    title = "{Initial state radiation in the Herwig 7 angular-ordered parton shower}",
    eprint = "2107.04051",
    archivePrefix = "arXiv",
    primaryClass = "hep-ph",
    reportNumber = "CERN-TH-2021-103, OUTP-21-18P, MCnet-21-13, IPPP/21/05",
    doi = "10.1007/JHEP01(2022)026",
    journal = "JHEP",
    volume = "01",
    pages = "026",
    year = "2022"
}

@article{Masouminia:2026udz,
    author = "Masouminia, M. R. and Richardson, P.",
    title = "{Gauge-invariant longitudinal modes in the Herwig 7 electroweak parton shower}",
    eprint = "2602.19927",
    archivePrefix = "arXiv",
    primaryClass = "hep-ph",
    reportNumber = "IPPP/25/91",
    doi = "10.1007/JHEP08(2026)160",
    journal = "JHEP",
    volume = "08",
    pages = "160",
    year = "2026"
}

@article{Holguin:2026trd,
    author = {Holguin, Jack and Pl{\"a}tzer, Simon and Seymour, Michael H. and Sule, Siddharth},
    title = "{Studying the infrared behaviour of improved logarithmic accuracy parton showers with Herwig}",
    eprint = "2605.02622",
    archivePrefix = "arXiv",
    primaryClass = "hep-ph",
    reportNumber = "CERN-TH-2026-101, MCNET-26-09",
    doi = "10.1007/JHEP08(2026)146",
    journal = "JHEP",
    volume = "08",
    pages = "146",
    year = "2026"
}

@article{Hoang:2024nqi,
    author = {Hoang, Andr{\'e} H. and Jin, Oliver L. and Pl{\"a}tzer, Simon and Samitz, Daniel},
    title = "{Matching hadronization and perturbative evolution: the cluster model in light of infrared shower cutoff dependence}",
    eprint = "2404.09856",
    archivePrefix = "arXiv",
    primaryClass = "hep-ph",
    reportNumber = "UWThPh-2023-23, MCnet-24-05",
    doi = "10.1007/JHEP07(2025)005",
    journal = "JHEP",
    volume = "07",
    pages = "005",
    year = "2025"
}

@article{Gieseke:2025mcy,
    author = {Gieseke, Stefan and Kiebacher, Stefan and Pl{\"a}tzer, Simon and Priedigkeit, Jan},
    title = "{Phenomenological constraints of the building blocks of the cluster hadronization model}",
    eprint = "2505.14542",
    archivePrefix = "arXiv",
    primaryClass = "hep-ph",
    reportNumber = "MCnet-25-10, KA-TP-14-2025",
    doi = "10.1140/epjc/s10052-025-14511-4",
    journal = "Eur. Phys. J. C",
    volume = "85",
    number = "7",
    pages = "796",
    year = "2025"
}

@article{Divisova:2025xqp,
    author = "Divisova, Michaela and Myska, Miroslav and Sarmah, Pratixan and Si{\'o}dmok, Andrzej",
    title = "{Herwig 7 with the Lund string model: tuning and comparative hadronization studies}",
    eprint = "2509.02348",
    archivePrefix = "arXiv",
    primaryClass = "hep-ph",
    reportNumber = "CERN-TH-2025-179, MCNET-25-22",
    doi = "10.1140/epjc/s10052-025-15182-x",
    journal = "Eur. Phys. J. C",
    volume = "86",
    number = "1",
    pages = "3",
    year = "2026"
}

@article{Christiansen:2015yqa,
    author = "Christiansen, Jesper R. and Skands, Peter Z.",
    title = "{String Formation Beyond Leading Colour}",
    eprint = "1505.01681",
    archivePrefix = "arXiv",
    primaryClass = "hep-ph",
    reportNumber = "COEPP-MN-15-1, LU-TP-15-16, MCNET-15-09, COEPP-MN-15-1, LU-TP-15-16, MCNET-15-09",
    doi = "10.1007/JHEP08(2015)003",
    journal = "JHEP",
    volume = "08",
    pages = "003",
    year = "2015"
}

@article{Lee:2023hef,
    author = "Lee, Joon-Bin and Masouminia, M. R. and Seymour, Michael H. and Yang, Un-ki",
    title = "{Generalized angular-order parton showers in Herwig 7}",
    eprint = "2312.13125",
    archivePrefix = "arXiv",
    primaryClass = "hep-ph",
    reportNumber = "IPPP/23/73, MCnet-23-21",
    doi = "10.1007/JHEP08(2024)064",
    journal = "JHEP",
    volume = "08",
    pages = "064",
    year = "2024"
}

@article{Kim:2026mfk,
    author = "Kim, Taehee and Lee, Joon-Bin and Masouminia, M. R. and Seymour, Michael H. and Yang, Un-ki",
    title = "{Searching for new physics inside jets with the Herwig 7 generalised parton shower}",
    eprint = "2604.00617",
    archivePrefix = "arXiv",
    primaryClass = "hep-ph",
    reportNumber = "CERN-TH-2026-074, MCnet-26-05, IPPP-26-15",
    doi = "10.1007/JHEP10(2026)205",
    journal = "JHEP",
    volume = "10",
    pages = "205",
    year = "2026"
}

@article{Kulkarni:2024okx,
    author = {Kulkarni, Suchita and Masouminia, M. R. and Pl{\"a}tzer, Simon and Stafford, Dominic},
    title = "{Dark sector showers and hadronisation in Herwig 7}",
    eprint = "2408.10044",
    archivePrefix = "arXiv",
    primaryClass = "hep-ph",
    reportNumber = "IPPP/24/54, IPPP/24/54; PUBDB-2024-06237",
    doi = "10.1140/epjc/s10052-024-13587-8",
    journal = "Eur. Phys. J. C",
    volume = "84",
    number = "11",
    pages = "1210",
    year = "2024"
}

@article{Helenius:2024rth,
    author = {Helenius, Ilkka and Meinzinger, Peter and Pl{\"a}tzer, Simon and Richardson, Peter},
    title = "{Photoproduction in general-purpose event generators}",
    eprint = "2406.08026",
    archivePrefix = "arXiv",
    primaryClass = "hep-ph",
    reportNumber = "IPPP/24/30",
    doi = "10.21468/SciPostPhysCommRep.23",
    month = "6",
    year = "2024"
}

@article{Rosario:2024aht,
    author = {Rosario, Ivan and Campanario, Francisco and Pl{\"a}tzer, Simon},
    title = "{NLO QCD parton shower matching for $p p \rightarrow e^{+} \nu_e \mu^{-} \bar{\nu}_{\mu} \gamma + X$}",
    eprint = "2412.06504",
    archivePrefix = "arXiv",
    primaryClass = "hep-ph",
    doi = "10.1103/PhysRevD.111.094044",
    journal = "Phys. Rev. D",
    volume = "111",
    number = "9",
    pages = "094044",
    year = "2025"
}

@article{Gieseke:2024pqf,
    author = "Gieseke, Stefan and Horzela, Maximilian and Kaur, Manjit and Leonardi, Dari and Rabbertz, Klaus and Singla, Aayushi and Verstege, Cedric",
    title = "{Nonperturbative effects in triple-differential dijet and Z+jet production at the LHC}",
    eprint = "2412.19694",
    archivePrefix = "arXiv",
    primaryClass = "hep-ph",
    reportNumber = "KA-TP-19-2024",
    doi = "10.21468/SciPostPhys.21.2.033",
    journal = "SciPost Phys.",
    volume = "21",
    number = "2",
    pages = "033",
    year = "2026"
}

@article{Seymour:2024fmq,
    author = "Seymour, Michael H. and Sule, Siddharth",
    title = "{An Algorithm to Parallelise Parton Showers on a GPU}",
    eprint = "2403.08692",
    archivePrefix = "arXiv",
    primaryClass = "hep-ph",
    doi = "10.21468/SciPostPhysCodeb.33",
    month = "3",
    year = "2024"
}

@article{Seymour:2025fpu,
    author = "Seymour, Michael H. and Sule, Siddharth",
    title = "{An NLO-matched initial and final state parton shower on a GPU}",
    eprint = "2511.19633",
    archivePrefix = "arXiv",
    primaryClass = "hep-ph",
    doi = "10.21468/SciPostPhysCodeb.71",
    journal = "SciPost Phys. Codeb.",
    volume = "71",
    pages = "1",
    year = "2026"
}

@article{Forshaw:2025bmo,
    author = {Forshaw, Jeffrey R. and Pl{\"a}tzer, Simon and Gonz{\'a}lez, Fernando Torre},
    title = "{Exact colour evolution for jet observables}",
    eprint = "2502.12133",
    archivePrefix = "arXiv",
    primaryClass = "hep-ph",
    doi = "10.1007/JHEP02(2026)174",
    journal = "JHEP",
    volume = "02",
    pages = "174",
    year = "2026"
}

@article{Forshaw:2025fif,
    author = {Forshaw, Jeffrey R. and Pl{\"a}tzer, Simon and Gonz{\'a}lez, Fernando Torre},
    title = "{Fully differential soft gluon evolution at the amplitude level}",
    eprint = "2505.13183",
    archivePrefix = "arXiv",
    primaryClass = "hep-ph",
    doi = "10.1007/JHEP09(2025)207",
    journal = "JHEP",
    volume = "09",
    pages = "207",
    year = "2025"
}

@article{Chan:2023icm,
    author = "Chan, Jay and Ju, Xiangyang and Kania, Adam and Nachman, Benjamin and Sangli, Vishnu and Si{\'o}dmok, Andrzej",
    title = "{Integrating particle flavor into deep learning models for hadronization}",
    eprint = "2312.08453",
    archivePrefix = "arXiv",
    primaryClass = "hep-ph",
    doi = "10.1103/hgbg-k7js",
    journal = "Phys. Rev. D",
    volume = "111",
    number = "11",
    pages = "116015",
    year = "2025"
}

@article{Heller:2024onk,
    author = "Heller, Nick and Ilten, Phil and Menzo, Tony and Mrenna, Stephen and Nachman, Benjamin and Si{\'o}dmok, Andrzej and Szewc, Manuel and Youssef, Ahmed",
    title = "{Rejection Sampling with Autodifferentiation - Case study: Fitting a Hadronization Model}",
    eprint = "2411.02194",
    archivePrefix = "arXiv",
    primaryClass = "hep-ph",
    reportNumber = "FERMILAB-PUB-24-0784-CSAID, MCNET-24-18",
    month = "11",
    year = "2024"
}

@article{Gieseke:2025gfq,
    author = "Gieseke, Stefan and Kahlhoefer, Felix and Seebach, Henry",
    title = "{Branching ratios for Higgs-mixed scalars at the GeV scale from hadronisation models with conservation laws}",
    eprint = "2510.17961",
    archivePrefix = "arXiv",
    primaryClass = "hep-ph",
    reportNumber = "KA-TP-33-2025, TTP25-037, P3H-25-078",
    doi = "10.1016/j.physletb.2026.140321",
    journal = "Phys. Lett. B",
    volume = "875",
    pages = "140321",
    year = "2026"
}

@article{Behring:2025ilo,
    author = "Behring, Arnd and others",
    title = "{Flavoured jet algorithms: a comparative study}",
    eprint = "2506.13449",
    archivePrefix = "arXiv",
    primaryClass = "hep-ph",
    reportNumber = "CERN-TH-2025-113, IFJPAN-IV-2025-13, MCNET-25-14, MPP-2025-118, PUBDB-2025-01862",
    doi = "10.1007/JHEP09(2025)149",
    journal = "JHEP",
    volume = "09",
    pages = "149",
    year = "2025"
}

@article{Masouminia:2026nvg,
    author = "Masouminia, M. R. and Seymour, M. H. and Sule, S.",
    title = "{Testing and tuning the interleaved QCD+QED+EW angular-ordered shower in Herwig 7}",
    eprint = "2611.36403",
    archivePrefix = "arXiv",
    primaryClass = "hep-ph",
    reportNumber = "CERN-TH-2026-171, MCnet-26-38, IPPP-26-29",
    month = "11",
    year = "2026"
}

@article{Masouminia:2021kne,
    author = "Masouminia, M. R. and Richardson, P.",
    title = "{Implementation of angularly ordered electroweak parton shower in Herwig 7}",
    eprint = "2108.10817",
    archivePrefix = "arXiv",
    primaryClass = "hep-ph",
    reportNumber = "IPPP/21/21",
    doi = "10.1007/JHEP04(2022)112",
    journal = "JHEP",
    volume = "04",
    pages = "112",
    year = "2022"
}

@article{Platzer:2022jny,
    author = {Pl{\"a}tzer, Simon},
    title = "{Colour evolution and infrared physics}",
    eprint = "2204.06956",
    archivePrefix = "arXiv",
    primaryClass = "hep-ph",
    reportNumber = "UWTHPH-2020-87, MCnet-22-07",
    doi = "10.1007/JHEP07(2023)126",
    journal = "JHEP",
    volume = "07",
    pages = "126",
    year = "2023"
}

@article{Forshaw:2020wrq,
    author = {Forshaw, Jeffrey R. and Holguin, Jack and Pl{\"a}tzer, Simon},
    title = "{Building a consistent parton shower}",
    eprint = "2003.06400",
    archivePrefix = "arXiv",
    primaryClass = "hep-ph",
    reportNumber = "MAN/HEP/2020/002, UWTHPH-2020-8, MCnet-20-11",
    doi = "10.1007/JHEP09(2020)014",
    journal = "JHEP",
    volume = "09",
    pages = "014",
    year = "2020"
}

@article{Richardson:2018pvo,
    author = "Richardson, Peter and Webster, Stephen",
    title = "{Spin Correlations in Parton Shower Simulations}",
    eprint = "1807.01955",
    archivePrefix = "arXiv",
    primaryClass = "hep-ph",
    reportNumber = "IPPP/18/55, CERN-TH-2018-154, IPPP-18-55, MCNET-18-12",
    doi = "10.1140/epjc/s10052-019-7429-5",
    journal = "Eur. Phys. J. C",
    volume = "80",
    number = "2",
    pages = "83",
    year = "2020"
}

@article{DErrico:2011wfa,
    author = "D'Errico, Luca and Richardson, Peter",
    title = "{A Positive-Weight Next-to-Leading-Order Monte Carlo Simulation of Deep Inelastic Scattering and Higgs Boson Production via Vector Boson Fusion in Herwig++}",
    eprint = "1106.2983",
    archivePrefix = "arXiv",
    primaryClass = "hep-ph",
    reportNumber = "KA-TP-12-2011, SFB-CPP-11-29, MCNET-11-14, DCPT-11-66, IPPP-11-33",
    doi = "10.1140/epjc/s10052-012-2042-x",
    journal = "Eur. Phys. J. C",
    volume = "72",
    pages = "2042",
    year = "2012"
}

@article{Borsa:2024rmh,
    author = {Borsa, Ignacio and J{\"a}ger, Barbara},
    title = "{Parton-shower effects in polarized deep inelastic scattering}",
    eprint = "2404.07702",
    archivePrefix = "arXiv",
    primaryClass = "hep-ph",
    doi = "10.1007/JHEP07(2024)177",
    journal = "JHEP",
    volume = "07",
    pages = "177",
    year = "2024"
}

@article{Cruz-Martinez:2025ahf,
    author = "Cruz-Martinez, Juan and Hasenack, Toon and Hekhorn, Felix and Magni, Giacomo and Nocera, Emanuele R. and Rabemananjara, Tanjona R. and Rojo, Juan and Sharma, Tanishq and van Seeventer, Gijs",
    title = "{NNPDFpol2.0: a global determination of polarised PDFs and their uncertainties at next-to-next-to-leading order}",
    eprint = "2503.11814",
    archivePrefix = "arXiv",
    primaryClass = "hep-ph",
    reportNumber = "CERN-TH-2025-054",
    doi = "10.1007/JHEP07(2025)168",
    journal = "JHEP",
    volume = "07",
    pages = "168",
    year = "2025"
}

@article{HERMES:2006jyl,
    author = "Airapetian, A. and others",
    collaboration = "HERMES",
    title = "{Precise determination of the spin structure function g(1) of the proton, deuteron and neutron}",
    eprint = "hep-ex/0609039",
    archivePrefix = "arXiv",
    reportNumber = "DESY-06-142",
    doi = "10.1103/PhysRevD.75.012007",
    journal = "Phys. Rev. D",
    volume = "75",
    pages = "012007",
    year = "2007"
}

@article{COMPASS:2015mhb,
    author = "Adolph, C. and others",
    collaboration = "COMPASS",
    title = "{The spin structure function $g_1^{\rm p}$ of the proton and a test of the Bjorken sum rule}",
    eprint = "1503.08935",
    archivePrefix = "arXiv",
    primaryClass = "hep-ex",
    reportNumber = "CERN-PH-EP-2015-085",
    doi = "10.1016/j.physletb.2015.11.064",
    journal = "Phys. Lett. B",
    volume = "753",
    pages = "18--28",
    year = "2016"
}

@article{COMPASS:2016jwv,
    author = "Adolph, C. and others",
    collaboration = "COMPASS",
    title = "{Final COMPASS results on the deuteron spin-dependent structure function $g_1^{\rm d}$ and the Bjorken sum rule}",
    eprint = "1612.00620",
    archivePrefix = "arXiv",
    primaryClass = "hep-ex",
    reportNumber = "CERN-EP-2016-299",
    doi = "10.1016/j.physletb.2017.03.018",
    journal = "Phys. Lett. B",
    volume = "769",
    pages = "34--41",
    year = "2017"
}

@unpublished{Baldonado:2026PolarizedDISPheno,
    author = "Baldonado, Nicholas and Masouminia, Mohammad R. and Papaefstathiou, Andreas and Richardson, Peter",
    title = "{Phenomenological Investigations of Polarized Collisions with Herwig 7}",
    note = "In preparation",
    year = "2026"
}

@article{Catani:1996jh,
	author = "Catani, S. and Seymour, M. H.",
	title = "{The Dipole formalism for the calculation of QCD jet cross-sections at next-to-leading order}",
	eprint = "hep-ph/9602277",
	archivePrefix = "arXiv",
	reportNumber = "CERN-TH-96-28",
	doi = "10.1016/0370-2693(96)00425-X",
	journal = "Phys. Lett. B",
	volume = "378",
	pages = "287--301",
	year = "1996"
}

@article{Catani:2002hc,
	author = "Catani, Stefano and Dittmaier, Stefan and Seymour, Michael H. and Tr{\'o}cs{\'a}nyi, Zolt{\'a}n",
	title = "{The Dipole formalism for next-to-leading order QCD calculations with massive partons}",
	eprint = "hep-ph/0201036",
	archivePrefix = "arXiv",
	reportNumber = "CERN-TH-2001-305, DESY-01-099",
	doi = "10.1016/S0550-3213(02)00098-6",
	journal = "Nucl. Phys. B",
	volume = "627",
	pages = "189--265",
	year = "2002"
}

@article{Bellm:2017ktr,
	author = {Bellm, Johannes and Gieseke, Stefan and Pl{\"a}tzer, Simon},
	title = "{Merging NLO Multi-jet Calculations with Improved Unitarization}",
	eprint = "1705.06700",
	archivePrefix = "arXiv",
	primaryClass = "hep-ph",
	reportNumber = "IPPP-17-39, KA-TP-20-2017, MAN-HEP-2017-07, UWTHPH-2017-9, MCNET-17-07, HERWIG-2017-01",
	doi = "10.1140/epjc/s10052-018-5723-2",
	journal = "Eur. Phys. J. C",
	volume = "78",
	number = "3",
	pages = "244",
	year = "2018"
}

@article{Frixione:2002ik,
	author = "Frixione, Stefano and Webber, Bryan R.",
	title = "{Matching NLO QCD computations and parton shower simulations}",
	eprint = "hep-ph/0204244",
	archivePrefix = "arXiv",
	reportNumber = "CAVENDISH-HEP-02-01, LAPTH-905-02, GEF-TH-2-2002",
	doi = "10.1088/1126-6708/2002/06/029",
	journal = "JHEP",
	volume = "06",
	pages = "029",
	year = "2002"
}

@article{Nason:2004rx,
	author = "Nason, Paolo",
	title = "{A New method for combining NLO QCD with shower Monte Carlo algorithms}",
	eprint = "hep-ph/0409146",
	archivePrefix = "arXiv",
	reportNumber = "BICOCCA-FT-04-11",
	doi = "10.1088/1126-6708/2004/11/040",
	journal = "JHEP",
	volume = "11",
	pages = "040",
	year = "2004"
}

@article{Frixione:2007vw,
	author = "Frixione, Stefano and Nason, Paolo and Oleari, Carlo",
	title = "{Matching NLO QCD computations with Parton Shower simulations: the POWHEG method}",
	eprint = "0709.2092",
	archivePrefix = "arXiv",
	primaryClass = "hep-ph",
	reportNumber = "BICOCCA-FT-07-9, GEF-TH-21-2007",
	doi = "10.1088/1126-6708/2007/11/070",
	journal = "JHEP",
	volume = "11",
	pages = "070",
	year = "2007"
}

@article{Jadach:2015mza,
	author = "Jadach, S. and P{\l}aczek, W. and Sapeta, S. and Si{\'o}dmok, A. and Skrzypek, M.",
	title = "{Matching NLO QCD with parton shower in Monte Carlo scheme {\textemdash} the KrkNLO method}",
	eprint = "1503.06849",
	archivePrefix = "arXiv",
	primaryClass = "hep-ph",
	reportNumber = "IFJPAN-IV-2015-1, CERN-PH-TH-2015-061, MCNET-15-06",
	doi = "10.1007/JHEP10(2015)052",
	journal = "JHEP",
	volume = "10",
	pages = "052",
	year = "2015"
}

@article{Jadach:2016qti,
	author = "Jadach, S. and Nail, G. and P{\l}aczek, W. and Sapeta, S. and Si{\'o}dmok, A. and Skrzypek, M.",
	title = "{Monte Carlo simulations of Higgs-boson production at the LHC with the KrkNLO method}",
	eprint = "1607.06799",
	archivePrefix = "arXiv",
	primaryClass = "hep-ph",
	reportNumber = "IFJPAN-IV-2016-10, MAN-HEP-2016-13, MCNET-16-27, CERN-TH-2016-166, CERN-PH-TH-2016-166, KA-TP-23-2016",
	doi = "10.1140/epjc/s10052-017-4733-9",
	journal = "Eur. Phys. J. C",
	volume = "77",
	number = "3",
	pages = "164",
	year = "2017"
}

@article{Bodwin:1994jh,
    author = "Bodwin, Geoffrey T. and Braaten, Eric and Lepage, G. Peter",
    title = "{Rigorous QCD analysis of inclusive annihilation and production of heavy quarkonium}",
    eprint = "hep-ph/9407339",
    archivePrefix = "arXiv",
    reportNumber = "ANL-HEP-PR-94-24, FERMILAB-PUB-94-073-T, NUHEP-TH-94-5",
    doi = "10.1103/PhysRevD.55.5853",
    journal = "Phys. Rev. D",
    volume = "51",
    pages = "1125--1171",
    year = "1995",
    note = "[Erratum: Phys.Rev.D 55, 5853 (1997)]"
}

@article{Cooke:2023ldt,
    author = {Cooke, Naomi and Ilten, Philip and L{\"o}nnblad, Leif and Mrenna, Stephen},
    title = "{Non-relativistic quantum chromodynamics in parton showers}",
    eprint = "2312.05203",
    archivePrefix = "arXiv",
    primaryClass = "hep-ph",
    reportNumber = "FERMILAB-PUB-23-761-CSAID",
    doi = "10.1140/epjc/s10052-024-12760-3",
    journal = "Eur. Phys. J. C",
    volume = "84",
    number = "4",
    pages = "432",
    year = "2024"
}

@article{Eichten:2019hbb,
    author = "Eichten, Estia J and Quigg, Chris",
    title = "{Quarkonium wave functions at the origin: an update}",
    eprint = "1904.11542",
    archivePrefix = "arXiv",
    primaryClass = "hep-ph",
    reportNumber = "FERMILAB-PUB-19-176-T",
    month = "4",
    year = "2019"
}

@article{ATLAS:2017prf,
    author = "Aaboud, Morad and others",
    collaboration = "ATLAS",
    title = "{Measurement of quarkonium production in proton{\textendash}lead and proton{\textendash}proton collisions at $5.02~\mathrm {TeV}$ with the ATLAS detector}",
    eprint = "1709.03089",
    archivePrefix = "arXiv",
    primaryClass = "nucl-ex",
    reportNumber = "CERN-EP-2017-197, CERN-PH-EP-2017-197",
    doi = "10.1140/epjc/s10052-018-5624-4",
    journal = "Eur. Phys. J. C",
    volume = "78",
    number = "3",
    pages = "171",
    year = "2018"
}

@article{Amati:1979fg,
	author = "Amati, D. and Veneziano, G.",
	title = "{Preconfinement as a Property of Perturbative QCD}",
	reportNumber = "CERN-TH-2620",
	doi = "10.1016/0370-2693(79)90896-7",
	journal = "Phys. Lett. B",
	volume = "83",
	pages = "87--92",
	year = "1979"
}

@article{Webber:1983if,
	author = "Webber, B. R.",
	title = "{A QCD Model for Jet Fragmentation Including Soft Gluon Interference}",
	reportNumber = "CERN-TH-3713",
	doi = "10.1016/0550-3213(84)90333-X",
	journal = "Nucl. Phys. B",
	volume = "238",
	pages = "492--528",
	year = "1984"
}

@misc{Lonnblad:TheP8I,
    author = "L{\"o}nnblad, Leif and others",
    title = "{TheP8I: an interface between the Pythia8 and the ThePEG toolkit}",
    howpublished = "\url{https://gitlab.cern.ch/TheP8I/TheP8I}"
}

@article{Hoang:2018zrp,
    author = {Hoang, Andr{\'e} H. and Pl{\"a}tzer, Simon and Samitz, Daniel},
    title = "{On the Cutoff Dependence of the Quark Mass Parameter in Angular Ordered Parton Showers}",
    eprint = "1807.06617",
    archivePrefix = "arXiv",
    primaryClass = "hep-ph",
    reportNumber = "UWTHPH-2018-20, MCnet-18-17",
    doi = "10.1007/JHEP10(2018)200",
    journal = "JHEP",
    volume = "10",
    pages = "200",
    year = "2018"
}

@article{Seymour:2026plx,
    author = "Seymour, Michael H. and Si{\'o}dmok, Andrzej and Whitehead, James",
    title = "{Spurious Singularities in Dipole Subtraction Cross Sections and their Damping with Convergence Factors}",
    eprint = "2610.22102",
    archivePrefix = "arXiv",
    primaryClass = "hep-ph",
    reportNumber = "CERN-TH-2026-120, MCnet-26-32",
    month = "10",
    year = "2026"
}

@article{Sule:2026xda,
    author = "Sule, Siddharth",
    title = "{Towards Hadronisation on GPUs}",
    eprint = "2610.02318",
    archivePrefix = "arXiv",
    primaryClass = "hep-ph",
    month = "10",
    year = "2026"
}

@article{Baglio:2024gyp,
    author = "Baglio, Julien and others",
    title = "{Release note: VBFNLO 3.0}",
    eprint = "2405.06990",
    archivePrefix = "arXiv",
    primaryClass = "hep-ph",
    reportNumber = "DESY-24-043, KA-TP-09-2024",
    doi = "10.1140/epjc/s10052-024-13336-x",
    journal = "Eur. Phys. J. C",
    volume = "84",
    number = "10",
    pages = "1003",
    year = "2024"
}

@article{Bierlich:2024vqo,
    author = "Bierlich, Christian and Buckley, Andy and Butterworth, Jonathan Mark and G{\"u}tschow, Christian and L{\"o}nnblad, Leif and Procter, Tomasz and Richardson, Peter and Yeh, Yoran",
    title = "{Robust independent validation of experiment and theory: Rivet version 4 release note}",
    eprint = "2404.15984",
    archivePrefix = "arXiv",
    primaryClass = "hep-ph",
    reportNumber = "MCNET-24-05",
    doi = "10.21468/SciPostPhysCodeb.36",
    journal = "SciPost Phys. Codeb.",
    volume = "36",
    pages = "1",
    year = "2024"
}

@article{Grazette:2026lem,
    author = "Grazette, L. and Lohwasser, K. and Masouminia, M. R.",
    title = "{Coherent and Dissociative Photon-Induced Production in Herwig 7}",
    eprint = "2610.25855",
    archivePrefix = "arXiv",
    primaryClass = "hep-ph",
    reportNumber = "IPPP/26/73, MCnet-26-33",
    month = "10",
    year = "2026"
}

@article{Papaefstathiou:2025meh,
    author = "Papaefstathiou, Andreas and Tetlalmatzi-Xolocotzi, Gilberto",
    title = "{Triple Higgs boson production with two heavy scalars at the LHC via a simplified approach}",
    eprint = "2501.14866",
    archivePrefix = "arXiv",
    primaryClass = "hep-ph",
    reportNumber = "SI-HEP-2024-34, P3H-25-002",
    doi = "10.1140/epjc/s10052-026-16109-w",
    journal = "Eur. Phys. J. C",
    volume = "86",
    number = "7",
    pages = "891",
    year = "2026"
}

@article{Fuks:2025gjv,
    author = "Fuks, Benjamin and Papaefstathiou, Andreas and Tetlalmatzi-Xolocotzi, Gilberto",
    title = "{Extracting Higgs self-coupling constraints through triple Higgs boson production at future hadron colliders}",
    eprint = "2509.16364",
    archivePrefix = "arXiv",
    primaryClass = "hep-ph",
    reportNumber = "SI-HEP-2025-21, P3H-25-066, MCNET-25-24",
    doi = "10.1140/epjc/s10052-025-15051-7",
    journal = "Eur. Phys. J. C",
    volume = "85",
    number = "11",
    pages = "1309",
    year = "2025"
}

@article{Papaefstathiou:2026sfv,
    author = "Papaefstathiou, Andreas and Tetlalmatzi-Xolocotzi, Gilberto",
    title = "{Quadruple-Higgs boson production at the high-luminosity LHC}",
    eprint = "2608.16998",
    archivePrefix = "arXiv",
    primaryClass = "hep-ph",
    reportNumber = "SI-HEP-2026-18 P3H-26-062 MCNET-26-22, P3H-26-062, SI-HEP-2026-18",
    month = "8",
    year = "2026"
}

@article{Jadach:2016acv,
    author = "Jadach, S. and P{\l}aczek, W. and Sapeta, S. and Si{\'o}dmok, A. and Skrzypek, M.",
    title = "{Parton distribution functions in Monte Carlo factorisation scheme}",
    eprint = "1606.00355",
    archivePrefix = "arXiv",
    primaryClass = "hep-ph",
    reportNumber = "IFJPAN-IV-2016-9, CERN-TH-2016-132, MCNET-16-18",
    doi = "10.1140/epjc/s10052-016-4508-8",
    journal = "Eur. Phys. J. C",
    volume = "76",
    number = "12",
    pages = "649",
    year = "2016"
}

@article{Dasgupta:2020fwr,
    author = "Dasgupta, Mrinal and Dreyer, Fr{\'e}d{\'e}ric A. and Hamilton, Keith and Monni, Pier Francesco and Salam, Gavin P. and Soyez, Gregory",
    title = "{Parton showers beyond leading logarithmic accuracy}",
    eprint = "2002.11114",
    archivePrefix = "arXiv",
    primaryClass = "hep-ph",
    reportNumber = "CERN-TH-2020-026",
    doi = "10.1103/PhysRevLett.125.052002",
    journal = "Phys. Rev. Lett.",
    volume = "125",
    number = "5",
    pages = "052002",
    year = "2020"
}

@article{Bellm:2019owc,
    author = "Bellm, Johannes and Gellersen, Leif",
    title = "{High dimensional parameter tuning for event generators}",
    eprint = "1908.10811",
    archivePrefix = "arXiv",
    primaryClass = "hep-ph",
    reportNumber = "LU-TP-19-40, MCNET-19-20",
    doi = "10.1140/epjc/s10052-019-7579-5",
    journal = "Eur. Phys. J. C",
    volume = "80",
    number = "1",
    pages = "54",
    year = "2020"
}

@unpublished{matchboxmatchingtoappear,
	author = {Pl{\"a}tzer, Simon and Si{\'o}dmok, Andrzej and Whitehead, James},
	title = "{Negative weight reduction for NLO matching with Matchbox}",
	note = "In preparation",
	year = "2027"
}

@article{Ghira:2026vzw,
    author = {Ghira, Andrea and Mai, Lorenzo and Marzani, Simone and Reichelt, Daniel and Schumann, Steffen and St{\"o}cker, Leon},
    title = "{Phenomenology of heavy-flavour jet angularities at hadron colliders}",
    eprint = "2606.20798",
    archivePrefix = "arXiv",
    primaryClass = "hep-ph",
    reportNumber = "CERN-TH-2026-137, MCNET-26-14",
    doi = "10.1007/JHEP10(2026)230",
    journal = "JHEP",
    volume = "10",
    pages = "230",
    year = "2026"
}

@article{Campbell:2026aqe,
    author = {Campbell, John M. and H{\"o}che, Stefan and Knobbe, Max},
    title = "{Double-real corrections to $e^+e^-\to q\bar{q}$ with partial fractioned scalar radiators and identified particle kinematics mappings}",
    eprint = "2606.26247",
    archivePrefix = "arXiv",
    primaryClass = "hep-ph",
    reportNumber = "FERMILAB-PUB-26-0308-T, MCNET-26-20",
    doi = "10.1007/JHEP11(2026)146",
    journal = "JHEP",
    volume = "11",
    pages = "146",
    year = "2026"
}

@article{Buckley:2026tbf,
    author = "Buckley, Andy and Krauss, Frank and Meinzinger, Peter and Narendran, Vithyaban Anjelo",
    title = "{Particle-level parton densities and uncertainties for the resolved photon at NLO}",
    eprint = "2610.31224",
    archivePrefix = "arXiv",
    primaryClass = "hep-ph",
    reportNumber = "IPPP/26/77, MCnet-26-34, ZU-TH 43/26",
    month = "10",
    year = "2026"
}

@article{Gleisberg:2008fv,
    author = "Gleisberg, Tanju and Höche, Stefan",
    title = "{Comix, a new matrix element generator}",
    eprint = "0808.3674",
    archivePrefix = "arXiv",
    primaryClass = "hep-ph",
    reportNumber = "SLAC-PUB-13232, IPPP-08-31, DCPT-08-62, MCNET-08-08",
    doi = "10.1088/1126-6708/2008/12/039",
    journal = "JHEP",
    volume = "12",
    pages = "039",
    year = "2008"
}

@article{Krauss:2001iv,
    author = "Krauss, F. and Kuhn, R. and Soff, G.",
    title = "{AMEGIC++ 1.0: A Matrix element generator in C++}",
    eprint = "hep-ph/0109036",
    archivePrefix = "arXiv",
    reportNumber = "CAVENDISH-HEP-01-11",
    doi = "10.1088/1126-6708/2002/02/044",
    journal = "JHEP",
    volume = "02",
    pages = "044",
    year = "2002"
}

@article{Hoeche:2011fd,
    author = "Höche, Stefan and Krauss, Frank and Schönherr, Marek and Siegert, Frank",
    title = "{A critical appraisal of NLO+PS matching methods}",
    eprint = "1111.1220",
    archivePrefix = "arXiv",
    primaryClass = "hep-ph",
    reportNumber = "SLAC-PUB-14661, IPPP-11-67, DCPT-11-134, LPN11-58, FR-PHENO-2011-019, MCNET-11-24",
    doi = "10.1007/JHEP09(2012)049",
    journal = "JHEP",
    volume = "09",
    pages = "049",
    year = "2012"
}

@article{Krauss:2002up,
    author = "Krauss, F.",
    title = "{Matrix elements and parton showers in hadronic interactions}",
    eprint = "hep-ph/0205283",
    archivePrefix = "arXiv",
    doi = "10.1088/1126-6708/2002/08/015",
    journal = "JHEP",
    volume = "08",
    pages = "015",
    year = "2002"
}

@article{Hoeche:2009rj,
    author = "Höche, Stefan and Krauss, Frank and Schumann, Steffen and Siegert, Frank",
    title = "{QCD matrix elements and truncated showers}",
    eprint = "0903.1219",
    archivePrefix = "arXiv",
    primaryClass = "hep-ph",
    reportNumber = "ZU-TH-02-09, IPPP-09-14, DCPT-09-28, HD-THEP-09-2, MCNET-09-04",
    doi = "10.1088/1126-6708/2009/05/053",
    journal = "JHEP",
    volume = "05",
    pages = "053",
    year = "2009"
}

@article{Hoeche:2012yf,
    author = "Höche, Stefan and Krauss, Frank and Schönherr, Marek and Siegert, Frank",
    title = "{QCD matrix elements + parton showers: The NLO case}",
    eprint = "1207.5030",
    archivePrefix = "arXiv",
    primaryClass = "hep-ph",
    reportNumber = "SLAC-PUB-15191, IPPP-12-52, DCPT-12-104, LPN12-081, MCNET-12-09, FR-PHENO-2012-017",
    doi = "10.1007/JHEP04(2013)027",
    journal = "JHEP",
    volume = "04",
    pages = "027",
    year = "2013"
}

@article{Gehrmann:2012yg,
    author = "Gehrmann, Thomas and Höche, Stefan and Krauss, Frank and Schönherr, Marek and Siegert, Frank",
    title = "{NLO QCD matrix elements + parton showers in $e^+e^- \to \text{hadrons}$}",
    eprint = "1207.5031",
    archivePrefix = "arXiv",
    primaryClass = "hep-ph",
    reportNumber = "ZU-TH-11-12, SLAC-PUB-15190, IPPP-12-51, DCPT-12-102, LPN12-080, MCNET-12-08, FR-PHENO-2012-018",
    doi = "10.1007/JHEP01(2013)144",
    journal = "JHEP",
    volume = "01",
    pages = "144",
    year = "2013"
}

@article{Schonherr:2017qcj,
    author = {Sch{\"o}nherr, Marek},
    title = "{An automated subtraction of NLO EW infrared divergences}",
    eprint = "1712.07975",
    archivePrefix = "arXiv",
    primaryClass = "hep-ph",
    reportNumber = "CERN-TH-17-281, CERN-TH-2017-281, MCNET-17-24",
    doi = "10.1140/epjc/s10052-018-5600-z",
    journal = "Eur. Phys. J. C",
    volume = "78",
    number = "2",
    pages = "119",
    year = "2018"
}

@article{Biedermann:2017yoi,
    author = {Biedermann, Benedikt and Br{\"a}uer, Stephan and Denner, Ansgar and Pellen, Mathieu and Schumann, Steffen and Thompson, Jennifer M.},
    title = "{Automation of NLO QCD and EW corrections with Sherpa and Recola}",
    eprint = "1704.05783",
    archivePrefix = "arXiv",
    primaryClass = "hep-ph",
    doi = "10.1140/epjc/s10052-017-5054-8",
    journal = "Eur. Phys. J. C",
    volume = "77",
    pages = "492",
    year = "2017"
}

@article{Kallweit:2015dum,
    author = {Kallweit, Stefan and Lindert, Jonas M. and Maierhofer, Philipp and Pozzorini, Stefano and Sch{\"o}nherr, Marek},
    title = "{NLO QCD+EW predictions for $V$+jets including off-shell vector-boson decays and multijet merging}",
    eprint = "1511.08692",
    archivePrefix = "arXiv",
    primaryClass = "hep-ph",
    reportNumber = "DCPT-15-140, FR-PHENO-2015-014, IPPP-15-70, MCNET-15-23, ZU-TH-41-15, MITP-15-108",
    doi = "10.1007/JHEP04(2016)021",
    journal = "JHEP",
    volume = "04",
    pages = "021",
    year = "2016"
}

@article{Bothmann:2020sxm,
    author = "Bothmann, Enrico and Napoletano, Davide",
    title = "{Automated evaluation of electroweak Sudakov logarithms in Sherpa}",
    eprint = "2006.14635",
    archivePrefix = "arXiv",
    primaryClass = "hep-ph",
    doi = "10.1140/epjc/s10052-020-08596-2",
    journal = "Eur. Phys. J. C",
    volume = "80",
    number = "11",
    pages = "1024",
    year = "2020"
}

@article{Bothmann:2021led,
    author = {Bothmann, Enrico and Napoletano, Davide and Sch{\"o}nherr, Marek and Schumann, Steffen and Villani, Simon Luca},
    title = "{Higher-order EW corrections in $ZZ$ and $ZZj$ production at the LHC}",
    eprint = "2111.13453",
    archivePrefix = "arXiv",
    primaryClass = "hep-ph",
    reportNumber = "IPPP/21/51, MCNET-21-16",
    doi = "10.1007/JHEP06(2022)064",
    journal = "JHEP",
    volume = "06",
    pages = "064",
    year = "2022"
}

@article{Schumann:2007mg,
    author = "Schumann, Steffen and Krauss, Frank",
    title = "{A Parton shower algorithm based on Catani--Seymour dipole factorisation}",
    eprint = "0709.1027",
    archivePrefix = "arXiv",
    primaryClass = "hep-ph",
    reportNumber = "DCPT-07-86, IPPP-07-43",
    doi = "10.1088/1126-6708/2008/03/038",
    journal = "JHEP",
    volume = "03",
    pages = "038",
    year = "2008"
}

@article{Hoche:2012tae,
    author = {H{\"o}che, Stefan and Krauss, Frank and Sch{\"o}nherr, Marek and Siegert, Frank},
    title = "{$W+n$-jet predictions at the Large Hadron Collider at next-to-leading order matched with a parton shower}",
    eprint = "1201.5882",
    archivePrefix = "arXiv",
    primaryClass = "hep-ph",
    reportNumber = "SLAC-PUB-14859, IPPP-12-03, DCPT-12-06, LPN12-026, MCNET-12-01, FR-PHENO-2012-001",
    doi = "10.1103/PhysRevLett.110.052001",
    journal = "Phys. Rev. Lett.",
    volume = "110",
    number = "5",
    pages = "052001",
    year = "2013"
}

@article{Gutschow:2018tuk,
    author = {G{\"u}tschow, Christian and Lindert, Jonas M. and Sch{\"o}nherr, Marek},
    title = "{Multi-jet merged top-pair production including electroweak corrections}",
    eprint = "1803.00950",
    archivePrefix = "arXiv",
    primaryClass = "hep-ph",
    reportNumber = "CERN-TH-18-039, CERN-TH-2018-039, IPPP/18/13, MCnet-18-05, IPPP-18-13, MCNET-18-05",
    doi = "10.1140/epjc/s10052-018-5804-2",
    journal = "Eur. Phys. J. C",
    volume = "78",
    number = "4",
    pages = "317",
    year = "2018"
}

@article{Assi:2023rbu,
    author = {Assi, Benoit and H{\"o}che, Stefan},
    title = "{New approach to QCD final-state evolution in processes with massive partons}",
    eprint = "2307.00728",
    archivePrefix = "arXiv",
    primaryClass = "hep-ph",
    reportNumber = "FERMILAB-PUB-23-336-T, MCNET-23-09",
    doi = "10.1103/PhysRevD.109.114008",
    journal = "Phys. Rev. D",
    volume = "109",
    number = "11",
    pages = "114008",
    year = "2024"
}

@article{Hoche:2024dee,
    author = {H{\"o}che, Stefan and Krauss, Frank and Reichelt, Daniel},
    title = "{The Alaric parton shower for hadron colliders}",
    eprint = "2404.14360",
    archivePrefix = "arXiv",
    primaryClass = "hep-ph",
    reportNumber = "FERMILAB-PUB-24-0178-T, IPPP/24/20, MCNET-24-07",
    doi = "10.1103/PhysRevD.111.094032",
    journal = "Phys. Rev. D",
    volume = "111",
    number = "9",
    pages = "094032",
    year = "2025"
}

@article{Hoche:2025gsb,
    author = {H{\"o}che, Stefan and Krauss, Frank and Meinzinger, Peter and Reichelt, Daniel},
    title = "{Recoil-safe subtraction, matching and merging in $e^+e^-\to$ hadrons}",
    eprint = "2507.22837",
    archivePrefix = "arXiv",
    primaryClass = "hep-ph",
    reportNumber = "FERMILAB-PUB-25-0479-T, IPPP-25-49, ZU-TH 49/25, CERN-TH-2025-141, MCNET-25-18",
    doi = "10.1007/JHEP05(2026)219",
    journal = "JHEP",
    volume = "05",
    pages = "219",
    year = "2026"
}

@article{Sjostrand:1987su,
    author = "Sjöstrand, Torbjörn and van Zijl, Maria",
    title = "{A Multiple Interaction Model for the Event Structure in Hadron Collisions}",
    reportNumber = "LU-TP-87-5",
    doi = "10.1103/PhysRevD.36.2019",
    journal = "Phys. Rev. D",
    volume = "36",
    pages = "2019",
    year = "1987"
}

@article{Winter:2003tt,
    author = "Winter, Jan-Christopher and Krauss, Frank and Soff, Gerhard",
    title = "{A Modified cluster hadronization model}",
    eprint = "hep-ph/0311085",
    archivePrefix = "arXiv",
    reportNumber = "CERN-TH-2003-272",
    doi = "10.1140/epjc/s2004-01960-8",
    journal = "Eur. Phys. J. C",
    volume = "36",
    pages = "381--395",
    year = "2004"
}

@article{Chahal:2022rid,
    author = "Chahal, Gurpreet Singh and Krauss, Frank",
    title = "{Cluster Hadronisation in Sherpa}",
    eprint = "2203.11385",
    archivePrefix = "arXiv",
    primaryClass = "hep-ph",
    reportNumber = "IPPP/22/14",
    doi = "10.21468/SciPostPhys.13.2.019",
    journal = "SciPost Phys.",
    volume = "13",
    number = "2",
    pages = "019",
    year = "2022"
}


\end{document}